\documentclass[twocolumn,trackchanges]{aastex701}

\usepackage{siunitx}
\usepackage{amsmath}
\usepackage{placeins}
\usepackage{booktabs}
\usepackage{tabularx}
\usepackage{array}
\usepackage{makecell}
\usepackage{enumitem}

\begin{document}

\title{UV escape fraction of young massive star clusters and implications for the high-redshift universe}

\author[orcid=0009-0008-8224-3140]{Donglin Wu}
\affiliation{Department of Astronomy, Yale University, New Haven, CT 06511, USA}
\affiliation{Department of Astrophysics, American Museum of Natural History, New York, NY 10024, USA}
\email[show]{donglin.wu@yale.edu}  

\author[orcid=0000-0002-6116-1014 
]{Claude Cournoyer-Cloutier}
\affiliation{Max Planck Institute for Astrophysics, Karl-Schwarzschild-Straße 1, 85748 Garching bei München, Germany}
\email[]{cournoyc@mpa-garching.mpg.de}

\author[0000-0001-5222-9139]{Stefan Reissl}
\affiliation{Universit\"{a}t Heidelberg, Zentrum f\"{u}r Astronomie, Institut f\"{u}r Theoretische Astrophysik, Albert-Ueberle-Str.\ 2, 69120 Heidelberg, Germany}
\email{}

\author[orcid=0000-0001-5972-137X]{Brooke Polak}
\affiliation{Independent Researcher, Brooklyn, NY 11226, USA}
\email{}

\author[0000-0002-6593-3800]{Sabrina M. Appel}
\altaffiliation{NSF Astronomy \& Astrophysics Postdoctoral Fellow}
\affiliation{Department of Astrophysics, American Museum of Natural History, New York, NY 10024, USA}
\email{sappel@amnh.org}

\author[0000-0003-3479-4606]{Eric P. Andersson}
\affiliation{Department of Astrophysics, American Museum of Natural History, New York, NY 10024, USA}
\email{eandersson@amnh.org}

\author[orcid=0000-0002-0560-3172]{Ralf S.\ Klessen}
\affiliation{Universit\"{a}t Heidelberg, Zentrum f\"{u}r Astronomie, Institut f\"{u}r Theoretische Astrophysik, Albert-Ueberle-Str.\ 2, 69120 Heidelberg, Germany}
\affiliation{Universit\"{a}t Heidelberg, Interdisziplin\"{a}res Zentrum f\"{u}r Wissenschaftliches Rechnen, Im Neuenheimer Feld 225, 69120 Heidelberg, Germany}
\email{}

\author[orcid=0000-0003-0064-4060]{Mordecai-Mark Mac Low}
\affiliation{Department of Astrophysics, American Museum of Natural History, New York, NY 10024, USA}
\email{mordecai@amnh.org}

\begin{abstract}
At high redshift, a large fraction of stars are formed in star clusters. Therefore, understanding the escape of Lyman continuum (LyC) photons from massive star clusters is necessary to understand how early galaxies contribute to cosmic reionization. In this paper, we model LyC and far-ultraviolet escape fractions from simulations of massive star cluster formation and evolution carried out using TORCH, which resolves the stellar dynamics and feedback of individual stars. We compute these escape fractions in post-processing using a ray-tracing scheme and the radiative transfer code POLARIS, respectively.  
By examining the evolution in escape fractions for different clusters, we identify three important factors that modulate LyC escape: the initial mass and compactness of the cloud, the spatial distribution of the stars, and the number of massive stars ejected from the cloud. These three factors need to be carefully modeled in future reionization models. 
Through varying the dust-to-gas ratio (DGR) in post-processing, we also highlight the sensitivity of the observed FUV spectrum to the DGR. Thus, the DGR must be considered when interpreting JWST observations of high-redshift clusters, since high-redshift, low-metallicity galaxies likely have DGRs several orders of magnitude lower than the local universe. 

\end{abstract}



\section{Introduction} 
\label{sec:intro}

Cosmic reionization occurred over redshifts $z\sim6$--$10$, with a midpoint at $z\sim7.7$. During this period neutral atoms from recombination were re-ionized into free electrons and ions by Lyman continuum (LyC) photons with wavelengths below \SI{91.13}{\nano\meter} \citep{Becker2001, Fan2006, Planck2020}. High-redshift star-forming galaxies have been proposed as important contributors to reionization, if enough LyC photons escape from them and propagate into the intergalactic medium. 
It has been estimated that a LyC escape fraction of $10$--$30\%$ from star-forming galaxies is required to explain the cosmic reionization
inferred from cosmological probes \citep{Bolton2007, Bouwens2011, Finkelstein2012, Robertson2013, Robertson2015}. 

Due to absorption by the intergalactic medium \citep{Inoue2014}, the LyC escape fraction $f_{\rm esc,LyC}$ cannot be directly constrained observationally. Recent rest-frame far-ultraviolet\footnote{We define the FUV to be photons with wavelength between \SI{91.13}{\nano\meter} (13.6 eV) and \SI{221.4}{\nano\meter} (5.6 eV).} (FUV) observations by the JWST have allowed a few studies to infer $f_{\rm esc,LyC}$ of galaxies indirectly \citep{Choustikov2024, Mascia2024, Saxena2024,Gazagnes2025, Giovinazzo2026, Marques-Chaves2026}. However, there are significant source-to-source variations, with most objects having $f_{\rm esc,LyC} \lesssim 10\%$ and a few objects with extreme values $f_{\rm esc,LyC} \sim 1$ \citep[e.g.,][]{Marques-Chaves2026}. Other studies rely on empirical relations calibrated to low-redshift galaxies \citep[e.g.][]{Mascia2024}, introducing additional uncertainties. 

While observational challenges make numerical simulations essential for understanding LyC escape, current simulations have notable limitations.  
There have been disagreements over the LyC escape fraction obtained from galaxy-scale or larger-scale simulations \citep[e.g.][]{Ma2020, Rosdahl2022, Yeh2023, Bhagwat2024, Summerfield2026, Mehrotra2026, Choustikov2026}. Notably, while $f_{\rm esc,LyC}$ of galaxies is sensitive to LyC escape on cloud scales \citep{Ma2015, Paardekooper2015, Ma2020, Kostyuk2023}, current simulations do not fully capture LyC escape on those scales, introducing uncertainties. Some cosmological simulations adopt a fixed cloud-scale escape fraction \citep[e.g.][]{Ocvirk2020, Yeh2023}. Higher-resolution galaxy-scale simulations do not fully resolve substructure within star-forming clouds, have limited temporal resolution, and do not capture detailed stellar dynamics \citep{Ma2015, Ma2020, Rosdahl2022}. 

More fundamentally, there is no consensus on what physical conditions primarily govern the LyC escape process \citep{Choustikov2026}. This makes it challenging to develop physically motivated subgrid models for LyC escape on cloud scales. 
It is also difficult to draw connections to JWST observations for LyC escape to interpret their implications for cosmic reionization. 

Due to the high gas surface density in high-redshift galaxies, a large fraction of stars are formed in bound star clusters \citep{Kruijssen2012, Pfeffer2018, Adamo2020}. Recent JWST observations have found that massive ($\sim 10^6 \, M_\odot$) star clusters are relatively common in high-redshift galaxies \citep{Vanzella2023, Mowla2024, Adamo2024, Fujimoto2025}. 

Consequently, understanding $f_{\rm esc,LyC}$ for massive star clusters is an effective and essential approach to understanding LyC escape from high-redshift galaxies. 
By simulating LyC escape from massive star clusters, we can determine the physical conditions that govern this process (e.g., the initial conditions of the cloud and properties of the star clusters). This will support the construction of sub-grid models for $f_{\rm esc,LyC}$ in larger-scale simulations and the interpretation of JWST observations in the context of cosmic reionization.
Given absorption by the interstellar medium, $f_{\rm esc,LyC}$ of massive star clusters also provides an upper limit for $f_{\rm esc,LyC}$ of galaxies. 

In this paper, we use the Monte Carlo radiative transfer code POLARIS for FUV and an alternative ray-tracing scheme for LyC to post-process simulations of massive star clusters carried out using TORCH to compute the escape fractions at cloud scale.  
TORCH 
resolves stellar dynamics and feedback of individual stars. 
 
We then use the computed escape fractions and their evolution to understand what governs LyC escape and interpret JWST observations. In this paper, we argue that the initial conditions of the cloud and the spatial distribution of the stars, as well as dynamical interactions between stars, all modulate the LyC escape process, while the DGR substantially impacts interpretations of JWST observations. 

This paper is organized as follows. Section \ref{sec:method} introduces the TORCH simulations used in this paper and the two post-processing methods. Section \ref{sec:res} summarizes the result, with Section \ref{sec:f_FUV} focusing on $f_{\rm esc,FUV}$, Section \ref{sec:f_LyC} focusing on $f_{\rm esc,LyC}$, Section \ref{sec:runaway} focusing on the effect of runaway stars, and Section \ref{sec:obs} focusing on interpretations of JWST observations using simulations. We compare our results with previous works in Section \ref{sec:compare}, discuss the implications of our results for reionization in Section \ref{sec:reion} and the caveats to our results in Section \ref{sec:caveat}. Section \ref{sec:concl} concludes the paper.

\section{Methodology}
\label{sec:method}
\subsection{Star cluster formation models}

The simulations of star clusters were performed using TORCH \citep{Wall2019, Wall2020}, which is built on the Astrophysical MUltipurpose Software Environment \citep[AMUSE;][]{Portegies2009, Portegies2013, Pelupessy2013, Portegies2026}. TORCH couples the adaptive mesh refinement (AMR) magnetohydrodynamics (MHD) code \texttt{FLASH}  \citep{Fryxell2000, Dubey2014}, N-body stellar dynamics from \texttt{PETAR} (\citealt{Wang2020}, \citealt{Polak2024} for the implementation used in TORCH), stellar evolution from \texttt{SeBa} \citep{Portegies1996, Toonen2012}, and feedback from massive stars, including radiation, stellar winds and supernovae (see details in \citealt{Wall2020}). 

Unlike previous simulations of radiative escape from star clusters \citep[e.g.][]{Howard2018, Kim2019}, TORCH resolves individual stars. Star formation is modeled using a combination of sink and star particles. 
A sink particle is formed when gas reaches a sufficient density and satisfies the formation criteria described in \citet{Federrath2010}. Individual stars, with masses sampled from an initial mass function \citep[IMF;][]{Kroupa2002}, are then generated from the sink particle once it has accreted sufficient mass for each star \citep{Bate1995, Federrath2010}. The gravitational dynamics between all the star particles is then modeled using \texttt{PETAR}. 

We use two suites of TORCH simulations for post-processing. The first suite consists of three simulations (clouds M4, M5, M6) from \citet{Polak2024} and one unpublished simulation (cloud M7) from Polak et al.\ (in prep.). These clouds have an initial radius of 11.7 pc and initial masses ranging from $10^4~M_\odot$ to $10^7~M_\odot$. The second suite consists of three simulations (clouds MC1, MC2, MC3) from \citet{Cournoyer2024}. These clouds have an initial radius of 7 pc and initial masses ranging from $2 \times 10^4~M_\odot$ to $3.2 \times 10^5~M_\odot$. The difference in initial gas surface density results in different free-fall times for the different clouds. 

Clouds with different initial masses form different numbers of stars, with larger numbers of stars substantially increasing the computational cost. As a result, the simulations have different time steps and are evolved to different final times. Table \ref{tbl:sim_info} shows a summary of the cloud properties of the simulations used in this paper. The free-fall time reported in the table is defined as
\begin{equation}
\label{eq:t_ff}
t_{\rm ff} = \sqrt{\frac{3\pi}{32G\bar{\rho}}},\end{equation} 
where $G$ is the gravitational constant and $\bar{\rho}$ is the mean density. The snapshot cadence for our post-processing, shown in Table \ref{tbl:sim_info}, is chosen to balance between computation time and the need to capture short-term evolution in the clouds.

In addition to these differences in cloud properties, the two suites of simulations differ slightly in their implementations. A detailed discussion of the differences can be found in Section \ref{sec:caveat}.

We do not examine the evolution of the properties of cloud M7 in this paper, as the simulation is still ongoing and currently has not reached $t_\mathrm{ff}$. However, we include M7 in our comparison with JWST observations in Section \ref{sec:obs}.

\begin{table*}
\centering
\caption{Summary of simulations}
\label{tbl:sim_info}
\begin{tabular}{l*{7}{c}}
\toprule
Simulation Suite & \multicolumn{4}{c}{Suite 1} &  \multicolumn{3}{c}{Suite 2}  \\
Reference & \multicolumn{4}{c}{\citet{Polak2024} and Polak et al. (in prep.)} &  \multicolumn{3}{c}{\citet{Cournoyer2024}}  \\
\midrule
Name & \makebox[1.5cm][c]{M4} & \makebox[1.5cm][c]{M5} & \makebox[1.5cm][c]{M6} & \makebox[1.5cm][c]{M7} & \makebox[1.5cm][c]{MC1} & \makebox[1.5cm][c]{MC2} & \makebox[1.5cm][c]{MC3} \\
Cloud mass ($M_\odot$) & $10^4$ & $10^5$ & $10^6$ & $10^7$ & $2\times10^4$ & $8\times10^4$ & $3.2\times10^5$ \\
Initial surface density ($M_{\odot}~\mathrm{pc}^{-2}$) & 23.25 & 232.5 & 2325 & 23250 & 130 & 520 & 2080 \\
Free-fall time (Myr) & 6.7 & 2.1 & 0.67 & 0.21 & 2.17 & 1.08 & 0.542 \\
Final snapshot time (Myr) & 8.96 & 2.80 & 1.00 & 0.194 & 4.46 & 1.38 & 0.630 \\
Snapshot cadence (Myr) & 0.1 & 0.05 & 0.04 & \nodata  & 0.05 & 0.04 & 0.02 \\
\bottomrule
\end{tabular}

\end{table*}

\subsection{UV escape fraction}
In a young star cluster, ultraviolet (UV) radiation is dominated by newly formed massive stars.
While stars more massive than $20\,M_\odot$ only make up a tiny fraction of all stars, they contribute $\sim$60--$80\%$ of the total FUV luminosity and $\gtrsim 90\%$ of the total LyC luminosity (see Appendix \ref{apx:flux_recover} for further discussion). Because $>20\,M_\odot$ stars dominate the UV luminosity, using only those stars in the escape fraction calculation is well-motivated and results in relative errors of only a few percent.
We therefore, for computational efficiency, only include stars more massive than $20\,M_\odot$ during post-processing with both of our methods.

\subsubsection{POLARIS radiative transfer}
\label{sec:POLARIS}

We first post-process TORCH simulation outputs with POLARIS, a three-dimensional Monte Carlo radiative transfer code \citep{Reissl2016, Reissl2019}. The code was designed to model dust heating, emission, and absorption in MHD simulations including gas, dust, and radiation sources. 
POLARIS does not consider hydrogen gas ionization and absorption, and thus it can only accurately model radiation with wavelength greater than the Lyman limit (\SI{91.13}{\nano\meter}). In this paper, we used POLARIS to derive spectral energy distributions (SEDs) between \SI{91.13}{\nano\meter} and $0.7\,\mathrm{\mu m}$, which are then used to calculate the FUV escape fractions and compare with observations. 

POLARIS inputs include the grid geometry, the gas and dust distribution over the grid, the optical properties of dust, and the positions and spectra of the radiation sources. The full stellar spectra of the stars are not stored in TORCH simulation outputs, and the dust cross sections adopted in TORCH are wavelength-independent and cannot be used in POLARIS. Therefore, 
we derived these inputs as follows.

For zero-age main-sequence (ZAMS) stellar spectra, we created a mass-metallicity grid using the package \texttt{pystellibs} \citep{pystellibs}.
For stars with $4 \leq M/M_\odot \leq 94$, we adopted the OSTAR2002 \citep{Lanz2003} and BSTAR2006 \citep{Lanz2007} spectral libraries.
When lower-mass stars are included (e.g., in Appendix \ref{apx:flux_recover}), we adopted model spectra from \citet{Castelli2003} and from \citet{Lejeune1998} for stars with $0.4 \leq M/M_\odot \leq 3$ and $0.1 \leq M/M_\odot \leq 0.3$, respectively. 

We obtained the stellar spectra of the stars in TORCH simulations by interpolating on this mass-metallicity grid. The stellar spectra of a $94~M_\odot$ star is adopted for all stars more massive than $94~M_\odot$. To take into account stellar evolution, we computed the luminosity of each star at its age using \texttt{SeBa} \citep{Portegies1996} and scaled the interpolated ZAMS stellar spectra by the computed luminosity. The positions of the stars are imported directly from the TORCH simulation outputs. Throughout this paper, we set the metallicity of the stars to be $Z=0.01\,Z_\odot$, which is representative of metallicities of high-redshift galaxies (see Section \ref{sec:obs}).

We provide POLARIS with the \texttt{FLASH} AMR grid from the TORCH simulations, as well as the output gas density and temperature of each grid cell. The dust density is computed from the gas density, assuming a constant dust-to-gas ratio (DGR, $\varepsilon$). The DGR varies with metallicity (see, e.g., \citealt{RemyRuyer2014, DeVis2019}). For $Z = Z_\odot$, $\varepsilon \sim 0.01$ \citep[e.g.][]{Draine2007}. The DGR at low metallicity is poorly constrained. We thus vary the DGR from $10^{-2}$ to $10^{-7}$, in logarithmic steps of 1 dex. 

Notably, the TORCH simulations assume the Milky Way DGR and solar metallicity for both the gas and the star particles. The validity of varying the DGR and changing the metallicity only during post-processing is discussed in Section \ref{sec:caveat}. 

We also removed dust from grid cells where dust has sputtered.
TORCH assumes a fast and effective sputtering of dust by hot gas, where dust has sputtered in all cells with gas temperature greater than $300,000~\rm K$. We consider a more realistic dust sputtering scenario for our post-processing. The dust sputtering timescale is calculated as \citep{Draine1979,Tielens1994, Tsai1995, McKinnon2017}
\begin{equation}
\label{eq:tau_sp}
\begin{aligned}
      \tau_{\rm sp}  & = 0.17~\mathrm{Gyr} \left( \frac{\rho_g}{10^{-27}~\mathrm{g~cm^{-3}}}  \right)^{-1}  \\ & \qquad\qquad\times \left( \frac{a}{0.1~\mathrm{\mu m}} \right) \left[ \left( \frac{2\times10^{6}~\mathrm{K}}{T_g}\right)^{2.5} +1 \right],
\end{aligned}
\end{equation}
where $\rho_g$ is the gas density, $T_g$ is the gas temperature, and $a$ is the radius of the dust grain, for which we used the mass-weighted average radius of the adopted grain size distribution.
We assume that dust sputtering happens if $\tau_{\rm sp}$ is shorter than the time since the start of the simulation. This is the limit at which dust sputtering is maximized, since the gas has only been heated since the onset of star formation, which happens much later than the start of the simulation. However, we found that dust sputtering is relatively rare across the grid even under this limit and has insignificant impact on UV escape fraction (see Appendix \ref{apx:dust} for more information). 

We adopted the optical properties of dust from the THEMIS model \citep{Jones2017}. We set $40\%$ of the dust mass to consist of carbonaceous dust (CM20), $15\%$ to be pyroxene silicates (aPyM5) and $45\%$ to be olivine silicate (aOlM5). This composition remains broadly consistent with previous models and observations \citep{Mathis1977, Jones2017, Rogantini2019, Zeegers2019}. We adopted the canonical size distribution for the interstellar dust grains in the local universe, with a power-law exponent of $-3.5$ and grain radius between \SI{5}{\nano\meter} and \SI{250}{\nano\meter} \citep{Mathis1977}. 

After the dust and radiation sources are configured, we set up a large number of equally spaced detectors around the simulated cloud in POLARIS using HEALPix\footnote{\url{https://healpix.sourceforge.io/}} \citep{Gorski2005} and \texttt{HEALPY} \citep{Zonca2019}. We found that 588 detectors or more are sufficient to quantify the total UV escape fraction from a cloud precisely (with relative errors $\lesssim 1\%$), although more detectors are needed to study the anisotropy in UV escape fraction. Therefore, we used 588 detectors for POLARIS. 
We placed the detectors at a distance of 100 pc from the center of the grid. For each detector, the observed UV SED is computed by POLARIS. By comparing the observed SED with the intrinsic stellar spectra, we computed the FUV escape fraction $f_{\rm esc,~FUV}$, i.e., the total fraction of FUV radiation that escapes from the cloud.

\subsubsection{Ray-tracing optical depth estimation}
\label{sec:ray_trace}
LyC photons have energy $E\geq13.6\mathrm{~eV}$, which is sufficient to ionize a neutral hydrogen atom. This results in absorption of LyC photons by neutral hydrogen gas. We adapt the ray-tracing code from Cournoyer-Cloutier (in prep.) for our purpose and apply it to TORCH simulations to take into account gas absorption and estimate the LyC escape fraction and luminosity.

\begin{figure*}[t]
    \centering
    \includegraphics[width=0.9\linewidth]{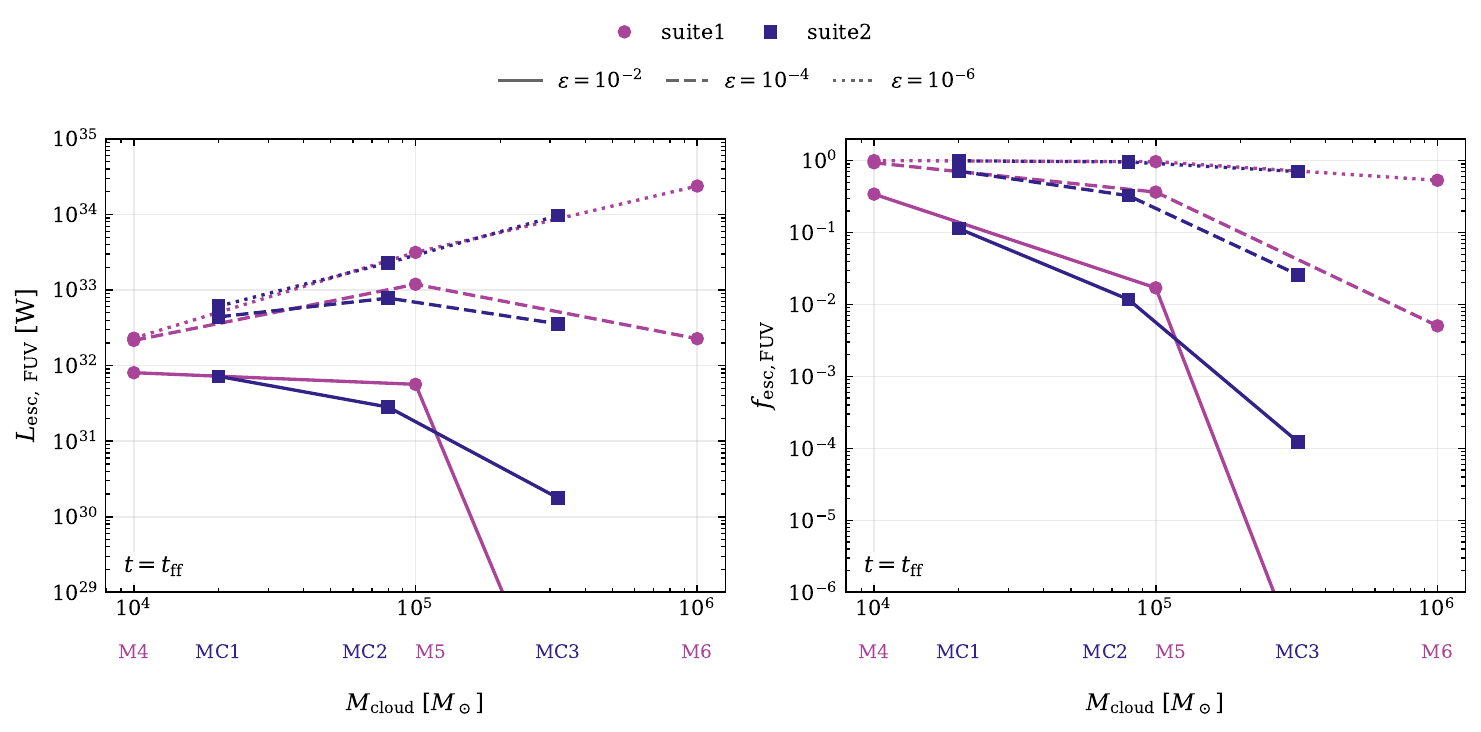}
    \caption{FUV escaped luminosity $L_{\rm esc,FUV}$ and FUV escape fraction $f_{\rm esc,FUV}$ for clouds of different masses $M_{\rm cloud}$ at their respective free-fall times $t_{\rm ff}$. Lines with different styles represent different DGRs $\varepsilon$ as given in the supertitle. The trend with cloud initial surface density $\Sigma_{\rm cloud}$ (see Table \ref{tbl:sim_info}) is similar to that with cloud mass, except that it becomes monotonic at high DGR ($\varepsilon=10^{-2}$), as M5 has a higher $M_{\rm cloud}$ but lower $\Sigma_{\rm cloud}$ than MC2.}
    \label{fig:FUV_tff}
\end{figure*}

For a cloud with many stars, the LyC escape fraction from the cloud $f_{\rm esc,~LyC}$ for a detector at the position $\mathbf{r_{\rm det}}$ can be computed as:
\begin{equation}
\label{eq:f_LyC}
    f_{\rm esc,~LyC}(\mathbf{r_{\rm det}}) = \frac{\sum^{N_{\rm stars}}_{i} L^{\rm lyc}_i \exp\big(-\tau_\nu(\mathbf{r}_{\ast i}, \mathbf{r_{\rm det}}) \big)}{\sum^{N_{\rm stars}}_{i} L^{\rm lyc}_i},
\end{equation}
where ${N_{\rm stars}}$ is the number of stars, index $i$ is the index of a given star, $L^{\rm lyc}_i$ is the intrinsic LyC luminosity of that star, $\mathbf{r}_{\ast i}$ is the position of the star, and $\tau_\nu(\mathbf{r}_{\ast i}, \mathbf{r_{\rm det}})$ is the optical depth from the star to the detector. Equation~(\ref{eq:f_LyC}) provides an estimate for the escape fraction considering only absorption, neglecting scattering or the full radiative transfer equation. 

For LyC photons, the optical depth is primarily due to neutral hydrogen gas absorption and dust absorption. We note that photons above 24.6 eV also experience absorption by neutral helium gas, which we ignore in this paper. The optical depth is thus given by:
\begin{equation}
\label{eq:optical_depth}
\begin{aligned}
    \tau_\nu(\mathbf{r}_{\ast i}, \mathbf{r_{\rm det}}) = \sigma_{\rm HI} & N_{\rm HI}(\mathbf{r}_{\ast i}, \mathbf{r_{\rm det}}) \\ & + \sigma_{\rm d}(\varepsilon) N_{\rm g,dust}(\mathbf{r}_{\ast i}, \mathbf{r_{\rm det}}),
\end{aligned}
\end{equation}
where $\sigma_{\rm HI}$ is the absorption cross section of neutral hydrogen gas, $\sigma_{\rm d}(\varepsilon)$ is the dust absorption cross section at a given DGR. $N_{\rm HI}(\mathbf{r}_{\ast i}, \mathbf{r_{\rm det}})$ is the column density of neutral hydrogen gas from the star to the detector, and $N_{\rm g,~dust}(\mathbf{r}_{\ast i}, \mathbf{r_{\rm det}})$ is the column density of gas in regions that contain dust. The column densities are computed using the \texttt{yt} package \citep{Turk2011} as:
\begin{equation}
    N_{\rm HI} = \int n_g f_{\rm neutral} \, dl, \quad 
    N_{\rm g,dust} = \int n_{g} f_{\rm dust} \, dl,
\end{equation}
where $n_g$ is the total gas number density, $f_{\rm neutral}$ is the neutral gas fraction, $l$ is distance along the path of the photons, and $f_{\rm dust}$ is a binary variable that indicates whether or not there is dust at a given position. The only dust destruction process we considered is dust sputtering, so $f_{\rm dust} = 0$ when dust has sputtered at a given position and $f_{\rm dust}=1$ otherwise. As in POLARIS, whether sputtering has happened is determined using the sputtering timescale given in Equation (\ref{eq:tau_sp}). 

Unlike in POLARIS, this ray-tracing code uses the intrinsic LyC luminosity stored in TORCH and the wavelength-independent absorption cross sections used by TORCH: $\sigma_{\rm HI} = 6.3\times10^{-18}~\mathrm{cm}^2$ and $\sigma_{\rm d} = 10^{-21}~\mathrm{cm}^2$ \citep{Draine2011a, Draine2011b}. If we assume a Milky Way DGR $\varepsilon = 0.01$ \citep[e.g.][]{Draine2007}, the dependence of $\sigma_{\rm d}$ on $\varepsilon$ can be expressed as: $\sigma_{\rm d}(\varepsilon) = (\varepsilon/0.01) \times 10^{-21}~\mathrm{cm}^2$. We do not adopt a more complex wavelength-dependent cross section or recompute the stellar spectra because the LyC SED is not of interest and the values adopted by TORCH are sufficient for computing the escape fractions. 

The detector setup in the ray-tracing code is similar to POLARIS. We use 732 equally spaced detectors around the simulated cloud, more than the number used in POLARIS, because we found that LyC escape can occur at smaller angular scales. 
The detectors are placed on the edge of but within the grid due to limitation of the package \texttt{yt} used to compute the column density. This differs from the implementation in POLARIS, but it has little effect on the escape fraction derived. 
A more detailed discussion on the differences between the two methods can be found in Section \ref{sec:caveat}.

\section{Results}
\label{sec:res}

\subsection{FUV escape fraction}
\label{sec:f_FUV}

\begin{figure*}[!tp]
    \centering
    \includegraphics[width=0.85\linewidth]{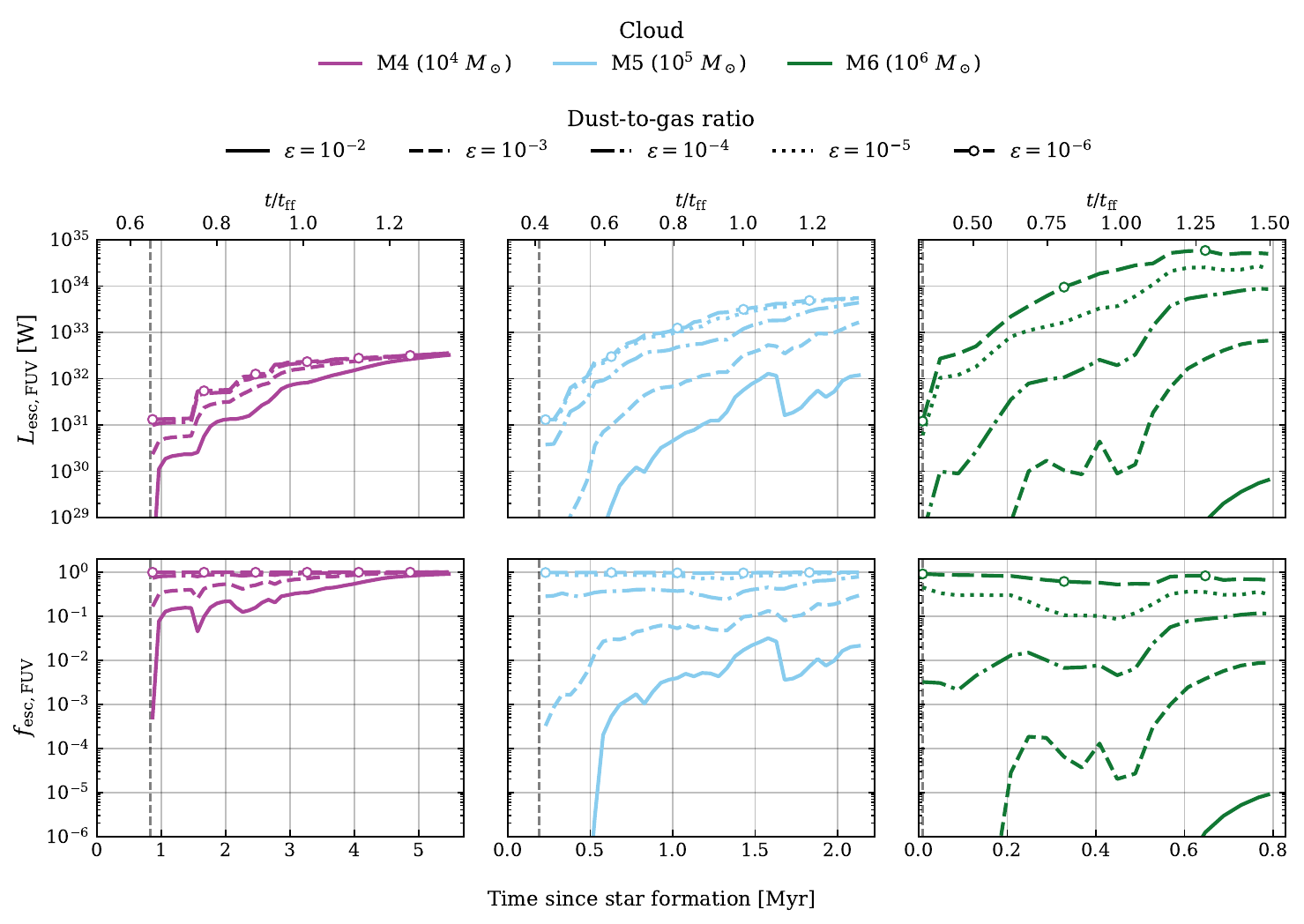}
    \caption{The evolution in FUV escaped luminosity ($L_{\rm esc,FUV}$) and FUV escape fraction ($f_{\rm esc,FUV}$) with time for M4 (left), M5 (middle) and M6 (right). The bottom axis shows time since star formation while the top axis shows time of simulation divided by free-fall time $t/t_{\rm ff}$. Lines with different style represent different DGRs adopted. The dashed vertical line in each panel represents the time at which the first massive ($>20\,M_{\odot}$) star forms. The dashed vertical line for M6 almost overlaps with the y-axis. }
    \label{fig:f_FUV1}

    \vspace{2mm}

    \centering
    \includegraphics[width=0.85\linewidth]{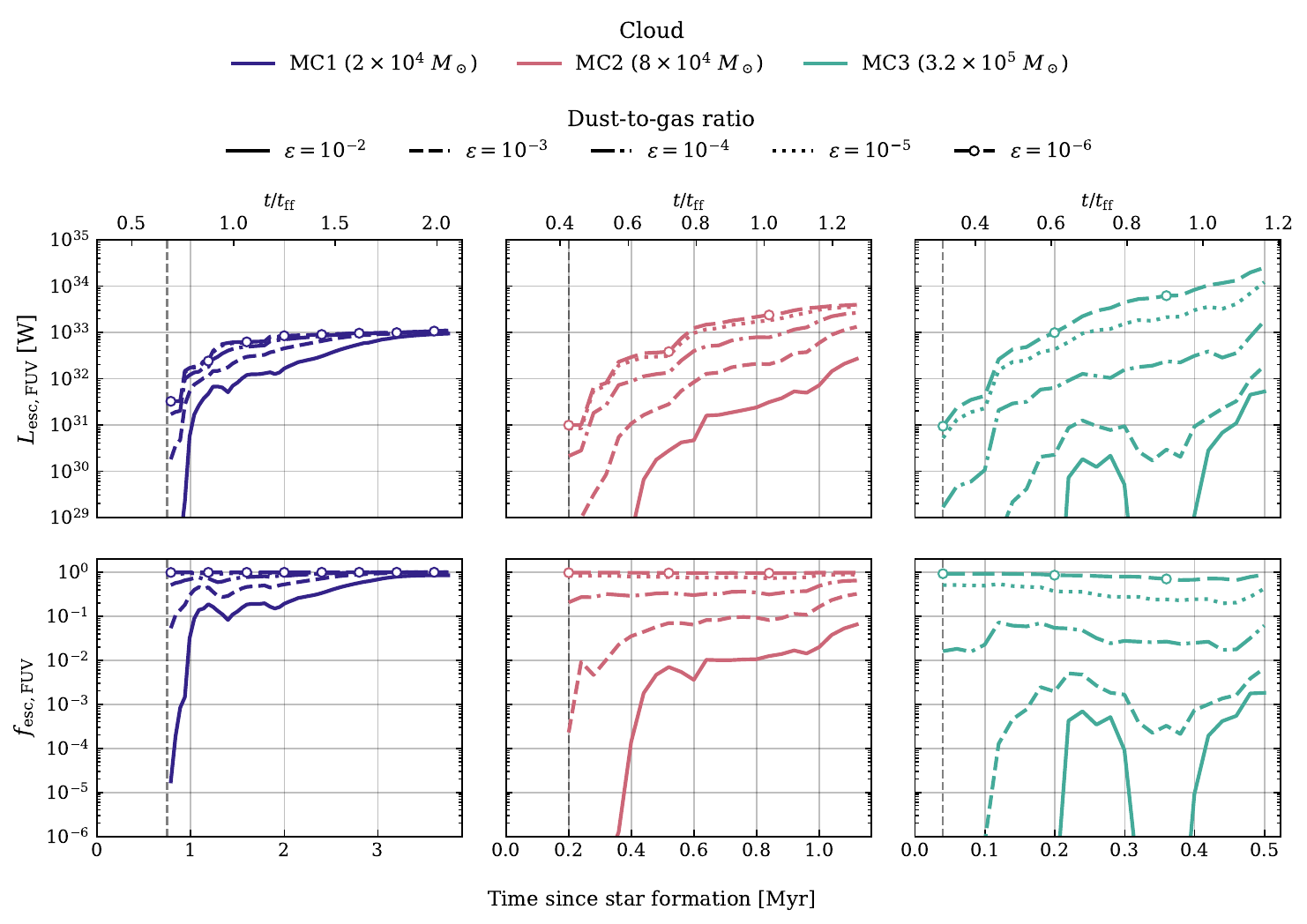}
    \caption{Same as Figure \ref{fig:f_FUV1} but for clouds MC1 (left), MC2 (middle) and MC3 (right). }
    \label{fig:f_FUV2}
\end{figure*}

Figure \ref{fig:FUV_tff} shows $L_{\rm esc,FUV}$ and $f_{\rm esc,FUV}$ for the clouds of different masses at different DGRs, when the simulations reach their respective free-fall times $t_{\rm ff}$. 
Figures \ref{fig:f_FUV1} and \ref{fig:f_FUV2} show the evolution of $L_{\rm esc,FUV}$ and $f_{\rm esc,FUV}$ over time for clouds M4, M5, M6, MC1, MC2, and MC3. The figures show that the FUV escape fraction generally increases over time, as the gas and dust are consumed by star formation and dispersed by feedback. The increase in FUV escaped luminosity over time is driven by the increase in FUV escape fraction and the increase in number of massive stars, as stars continue to form in the cloud.  

There is a notable drop in $f_{\rm esc,FUV}$ and $L_{\rm esc,FUV}$ for MC3 about 0.3 Myr after the onset of star formation, when the cloud has a high DGR of $\varepsilon=10^{-2}$. A likely explanation for the drop is a change in the spatial distribution of stars. Before that drop, stars formed in subclusters, some of which are relatively close to the cloud surface. By 0.3 Myr after star formation, gravity between the stars pulls the older stars into the central and denser regions of the cloud (see Figure 1 of \citealt{Cournoyer2024}). With a fixed DGR, there is more dust between the stars and the outside observer, and the FUV photons are absorbed more effectively.  

Figures~\ref{fig:FUV_tff} through~\ref{fig:f_FUV2} also highlight the strong sensitivity of $f_{\rm esc,FUV}$ and $L_{\rm esc,FUV}$ to the DGR. This sensitivity is strongest when there is significant absorption. For example, for the cloud with highest mass and gas surface density, M6, a decrease of DGR from $\varepsilon=10^{-2}$ to $\varepsilon=10^{-3}$ leads to an increase in $f_{\rm esc,FUV}$ and $L_{\rm esc,FUV}$ by more than three orders of magnitude. 
These figures also show that clouds of different masses require different DGRs to allow for complete FUV escape ($f_{\rm esc,FUV} \sim 1$). For example, when the DGR is about $10^{-4}$, $10^{-5}$ and $10^{-6}$, $f_{\rm esc,FUV}$ approaches unity in M4, M5 and M6 within 1 Myr after the onset of star formation, respectively. 

The sensitivity to the DGR arises from the optical depth. The DGR is proportional to dust column density and thus the optical depth (e.g., in Eq.~\ref{eq:optical_depth}). Since the escape fraction is approximated as a negative exponential of the optical depth, the dependence of $f_{\rm esc,FUV}$ on the DGR is highly nonlinear. Once the DGR is below a certain threshold, most radiation escapes from the cloud. Since the optical depth is also proportional to the gas surface density, a lower DGR is required for FUV escape from more massive and denser clouds.

The dependence of $f_{\rm esc,FUV}$ and $L_{\rm esc,FUV}$ on cloud mass $M_{\rm cloud}$ is thus heavily modulated by the DGRs adopted, as shown in Figure \ref{fig:FUV_tff}. 
When the DGR is low (e.g., $\varepsilon=10^{-4}$) and the absorption in FUV is insignificant, the more massive clouds have similar $f_{\rm esc,FUV}$ but higher $L_{\rm esc,FUV}$, since they have more massive stars and thus higher intrinsic luminosities. 
When the DGR is high (e.g., $\varepsilon=10^{-2}$), the more massive clouds have significantly lower $f_{\rm esc,FUV}$ and $L_{\rm esc,FUV}$. This suggests that at $t=t_{\rm ff}$, the more massive clouds have higher gas column density, which allows stronger dust absorption at a fixed DGR. 
This is expected as we know that the timescale for star formation scales with $t_{\rm ff}$. The star formation efficiencies for all clouds at $t=t_{\rm ff}$ are of the same order of magnitude ($32.7$--$51.6\%$ for Suite 1 and $24.0$--$32.6\%$ for Suite 2), meaning that the clouds that have higher initial mass still have more gas, and thus more dust.
This result also suggests that the relative contribution of star clusters of different masses and surface densities to the observed FUV luminosity of a galaxy depends on the DGR. 

\subsection{LyC escape fraction}
\label{sec:f_LyC}

Using the ray-tracing code described in Section \ref{sec:ray_trace}, we derived the LyC escape fraction $f_{\rm esc,LyC}$ and the total luminosity of LyC photons that escaped from the cloud $L_{\rm esc,LyC}$ for our simulations, with varying DGRs. 

Figure \ref{fig:LyC_tff} shows the $L_{\rm esc,LyC}$ and $f_{\rm esc,LyC}$ for the clouds of different masses at different DGRs, when the simulation reaches 1.25 times their respective free-fall time ($t=1.25\,t_{\rm ff}$). 
We use a later time than in Figure~\ref{fig:FUV_tff} because LyC photons only begin to escape from our most massive cloud at this time.
The figure shows that the LyC escape fraction and escaped luminosity, unlike the FUV quantities, are relatively insensitive to the DGR adopted. 
The LyC escape fraction is essentially the same for the cloud when the DGR is between $10^{-4}$ and $10^{-6}$.

This is because the optical depth is dominated by the neutral hydrogen gas, which has a much higher absorption cross section (see Section \ref{sec:ray_trace}). Before the gas in the cloud is dispersed more (which happens later than $t=1.25\,t_{\rm ff}$), dust absorption remains a secondary effect. 
This is subject to the caveat that there is much uncertainty in the dust cross sections and the cross section used in the ray-tracing code is smaller than the one used in POLARIS (see more discussion in Section \ref{sec:caveat}). Despite this caveat, it is reasonable to focus on gas absorption for LyC photons and take into account secondary dust absorption afterwards. 


As shown in Figure \ref{fig:LyC_tff}, we found that at $t=1.25\,t_{\rm ff}$, clouds more massive than M4 have LyC escape fraction much lower than 1, with the most massive cloud M6 having $f_{\rm esc,LyC} \sim 10^{-5}$. The difference in $L_{\rm esc,LyC}$ between clouds of different masses is less significant, as the intrinsic luminosity of the star clusters formed is higher for more massive clouds. Interestingly, when dust absorption is insignificant, the intermediate-mass star clusters are brightest in LyC at $t=1.25\,t_{\rm ff}$.  

The difference in $f_{\rm esc,LyC}$ reflects the considerable amount of neutral gas that remains in the massive clouds and continues to absorb LyC photons. 
This trend, just like that for $f_{\rm esc,FUV}$, can be partly explained by the fact that the timescale of star formation scales with $t_{\rm ff}$. At $t=1.25\,t_{\rm ff}$, the star formation efficiencies of clouds of different masses are of the same order of magnitude ($36.2$--$82.7\%$ for Suite 1 and $34.9$--$58.9\%$ for Suite 2), and the more massive clouds have more gas remaining due to their higher initial mass.

However, since only neutral hydrogen gas absorbs LyC photons, the dispersal and ionization of neutral gas by stellar feedback are equally important mechanisms to be considered. Unlike star formation, the timescale at which feedback-driven dispersal or ionization happen after the onset of star formation is not proportional to $t_{\rm ff}$. This timescale for feedback-driven LyC escape is discussed in detail in the following subsections.

\subsubsection{Theoretical timescales for gas ionization and photoevaporation}
\label{sec:lyc_time_theory}
If we ignore the geometry of the system and assume a constant fraction of photons consumed by recombination, the ionization timescale $t_{\rm ion}$ can be estimated as:
\begin{equation}
\label{eq:t_ion}
    t_{\rm ion} \sim \frac{M_{\rm HI}}{m_{\rm H} (1-f_{\rm rec})Q_{\rm LyC}}
\end{equation}
where  $M_{\rm HI}$ is the total mass of neutral hydrogen gas, $m_{\rm H}$ is the mass of a hydrogen atom, $f_{\rm rec}$ is the constant fraction of photons consumed by recombination, and $Q_{\rm LyC}$ is the production rate of LyC photons. If we only consider ionization and star formation activity, $M_{\rm HI} \simeq (1-\mathrm{SFE})M_{\rm cloud}$, where $\mathrm{SFE}$ is the star formation efficiency. The LyC rate $Q_{\rm LyC} \propto N_* \propto \mathrm{SFE}\,M_{\rm cloud}$, canceling the explicit mass dependence of the numerator, so 
\begin{equation}
 t_\mathrm{ion} \propto \frac{(1-\mathrm{SFE})M_{\rm cloud}}{\mathrm{SFE}\,M_{\rm cloud}}
= \frac{1-\mathrm{SFE}}{\mathrm{SFE}},
\end{equation}
For clouds with similar SFEs, the ionization timescales $t_\mathrm{ion}$ are thus comparable. 

The massive clusters in our simulations are in  early stages of star formation. Except for M4 and MC1, less than 3 Myr has elapsed since star formation began. This means that no supernovae have exploded in the massive clusters. Stellar winds inject much less energy than radiation \citep{abbott1982, reynolds1990,Polak2024}. Therefore, gas dispersal is primarily driven by radiation, just as ionization is. A good estimate for the gas dispersal timescale would therefore be the photoevaporation timescale. 

\citet{Matzner2002} calculated the momentum of an expanding \ion{H}{2} region to show that the mass photoevaporated by LyC radiation
\begin{equation}
    \Delta M_{\rm phot} \propto t^{\prime~9/7}~N_{H}^{-3/14}~M_{\rm cloud}^{1/14}~Q_{\rm LyC}^{4/7},
\end{equation}
where $t^{\prime}$ is the time elapsed since photoevaporation began, and $N_{H}$ is the cloud column density. The timescale at which the entire cloud is photoevaporated would therefore be when $\Delta M_{\rm phot} = M_{\rm HI} \approx (1-\mathrm{SFE})\,M_{\rm cloud}$. The column density of the cloud scales with its mass $N_{H} \propto M_{\rm cloud}$, and $Q_{\rm LyC} \propto \mathrm{SFE}\,M_{\rm cloud}$ as before. Rearranging the equation gives us that the timescale of photoevaporation $t_{\rm phot}$:
\begin{equation}
\label{eq:t_phot}
    t_{\rm phot} \propto M_{\rm cloud}^{4/9},
\end{equation}
which increases with $M_{\rm cloud}$. The dependence on $\mathrm{SFE}$ is dropped from this equation for simplicity, but $t_{\rm phot}$ decreases with increasing $\mathrm{SFE}$ as expected. 

Alternatively, \citet{Fukushima2018} derived the timescale for the radius of an expanding \ion{H}{2} region to reach the cloud radius $R_{\rm cloud}$:
\begin{equation}
\label{eq:t_HII}
    t_\mathrm{H\,II} \propto \mathrm{SFE}^{-1/4}\, R_{\rm cloud}^{1/4}\, M_{\rm cloud}^{1/4}.
\end{equation}
This can be considered as another estimate for the photoevaporation timescale, in which the geometry is more important. Clouds in each suite of our simulations have the same radius, so the dependence on $R_{\rm cloud}$ is only important when comparing clouds across different suites. 

In this section, we have presented one estimate for the ionization timescale and two estimates for the timescale for gas dispersal due to photoevaporation. The ionization timescale is geometry-independent, while the two estimates for gas dispersal timescale account for the expansion of \ion{H}{2} regions in space. 

If we consider the explicit dependence on cloud mass, the ionization timescale is independent of $M_{\rm cloud}$, while the gas dispersal timescale increases with $M_{\rm cloud}$. The timescales, however, are also dependent on the SFE, which implicitly depends on $M_{\rm cloud}$. If star formation begins simultaneously in all clouds, more massive clouds tend to have higher instantaneous SFEs \citep[e.g.][]{Polak2024} at a given time. We thus expect the gas dispersal timescale to scale less steeply with cloud mass than the explicit dependence in either relation ($M_{\rm cloud}^{4/9}$ in Eq.~\ref{eq:t_phot} or $M_{\rm cloud}^{1/4}$ in Eq.~\ref{eq:t_HII}), and the ionization timescale to decrease with increasing $M_{\rm cloud}$. The modulation due to SFE, however, is expected to be much weaker than the explicit dependence on cloud mass, since cloud masses differ by orders of magnitude, while SFEs typically differ by only a factor of a few. For example, the largest differences in SFE at $t=t_{\rm ff}$ and $t=1.25 \, t_{\rm ff}$ are a factor of $\lesssim 1.5$ and $\lesssim 2.3$, respectively, between M4 and M6, whose masses differ by a factor of 100. 


\subsubsection{Timescale for feedback-driven LyC escape in simulations}
\label{sec:lyc_time}
\begin{figure*}
    \centering
    \includegraphics[width=0.9\linewidth]{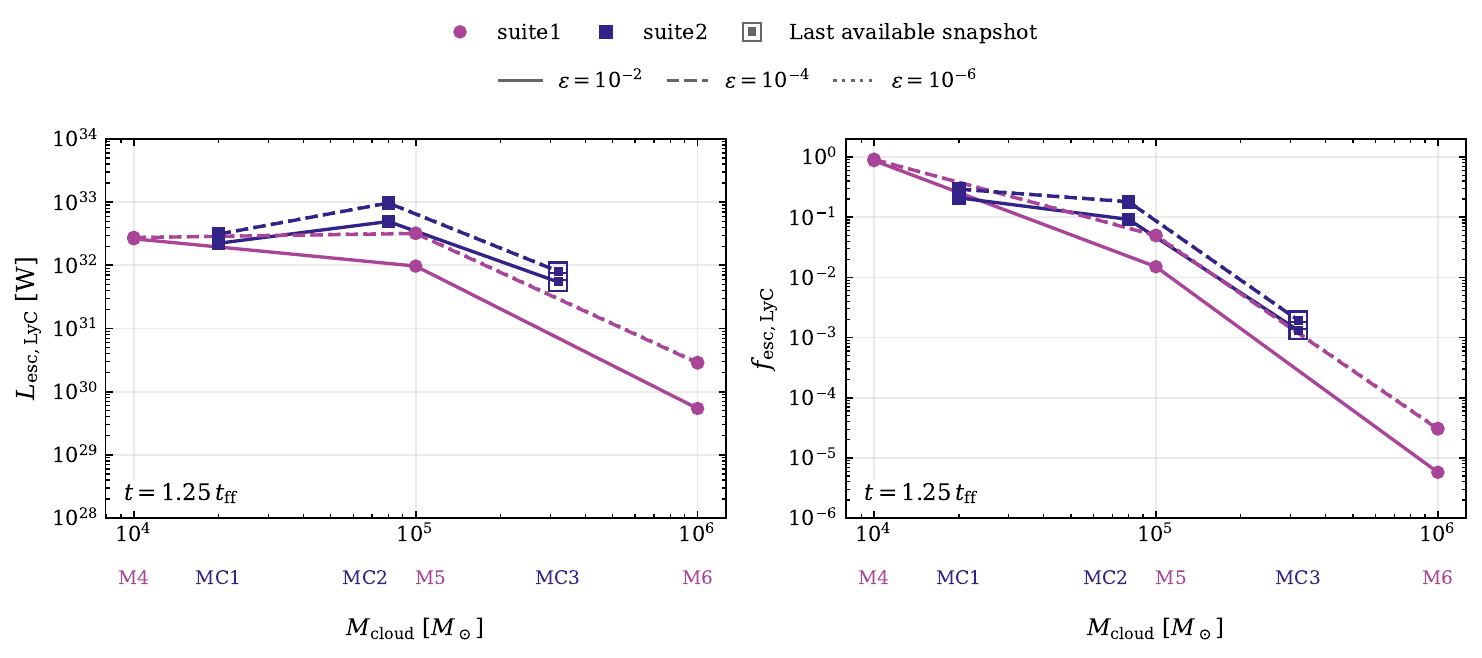}
    \caption{LyC escaped luminosity ($L_{\rm esc,LyC}$) and LyC escape fraction ($f_{\rm esc,LyC}$) for the different clouds at $t=1.25 \, t_{\rm ff}$). Lines with different styles represent different DGRs. The line for $\varepsilon=10^{-4}$ overlaps with the line for $\varepsilon=10^{-6}$. The MC3 simulation has not reached $t=1.25\,t_{\rm ff}$, so the value for last available snapshot ($t \approx 1.16\,t_{\rm ff}$) is used. }
    \label{fig:LyC_tff}
\end{figure*}

According to Equation (\ref{eq:t_ff}), $t_{\rm ff}$ is shorter for more massive and denser clouds and scales as $M_{\rm cloud}^{-1/2}$ for clouds with the same radius. 
We have shown that the ionization and gas dispersal timescales are not expected to decrease with $M_{\rm cloud}$ more steeply than $t_{\rm ff}$ does, and may instead increase with $M_{\rm cloud}$ or remain approximately constant. Therefore, at $t=1.25\,t_{\rm ff}$, a smaller percentage of gas is dispersed in more massive clouds. This corresponds to a lower $f_{\rm esc,LyC}$, as shown in Figure \ref{fig:LyC_tff}. 

\begin{figure*}
    \centering
    \includegraphics[width=0.75\linewidth]{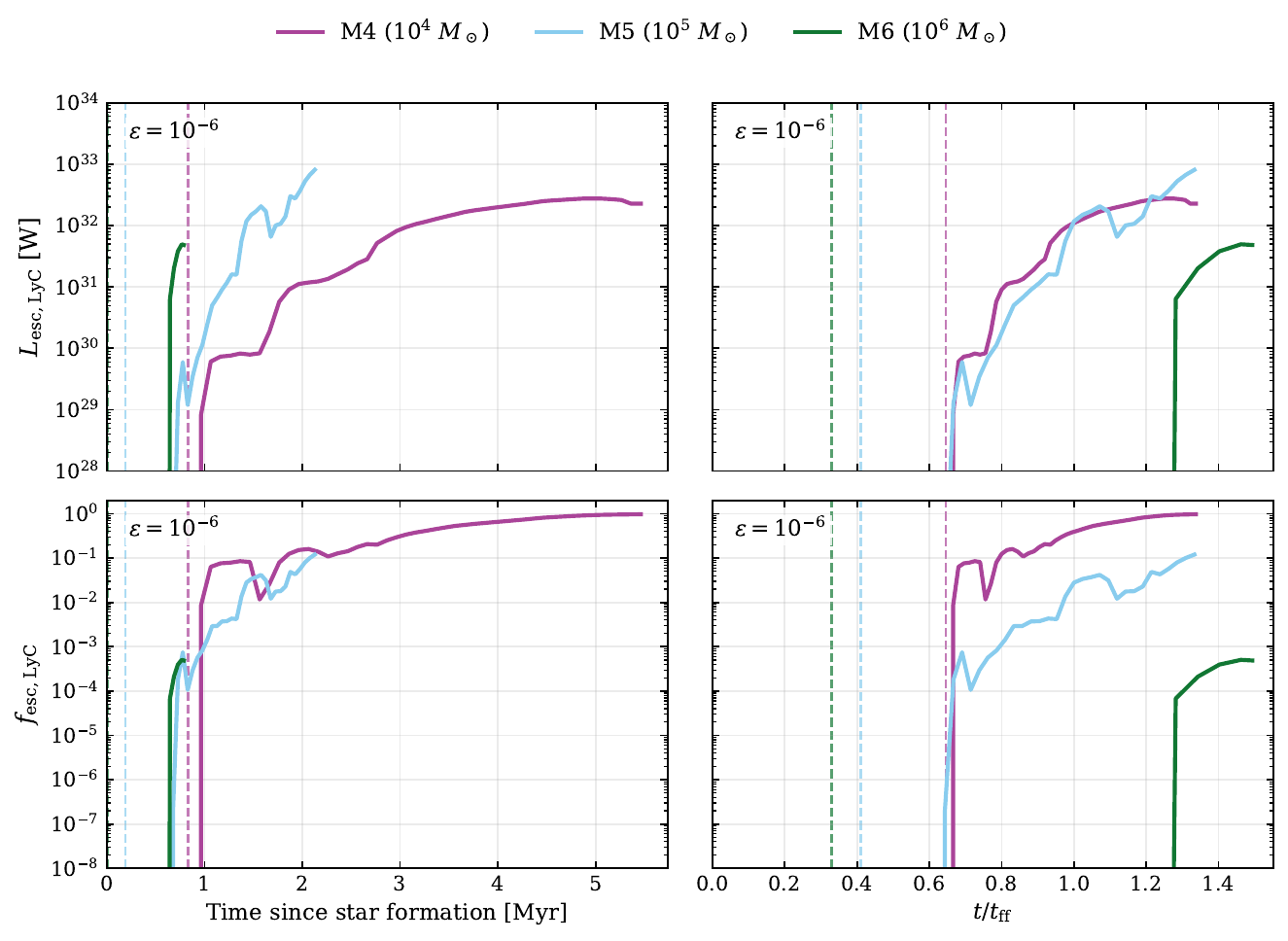}
    \caption{The evolution in LyC escaped luminosity ($L_{\rm esc,LyC}$) and LyC escape fraction ($f_{\rm esc,LyC}$) with time for M4 (blue), M5 (light red) and M6 (light green) when the DGR is $\varepsilon=10^{-6}$. The left panel shows the evolution in time since star formation while right panel shows the evolution in $t/t_{\rm ff}$. The dashed vertical lines in each panel indicate the time at which the first massive ($>20\,M_{\odot}$) star forms, and the colors represent the cloud. The dashed vertical line for M6 almost overlaps with the y-axis. }
    \label{fig:f_LyC1}

    \vspace{2mm}

    \centering
    \includegraphics[width=0.75\linewidth]{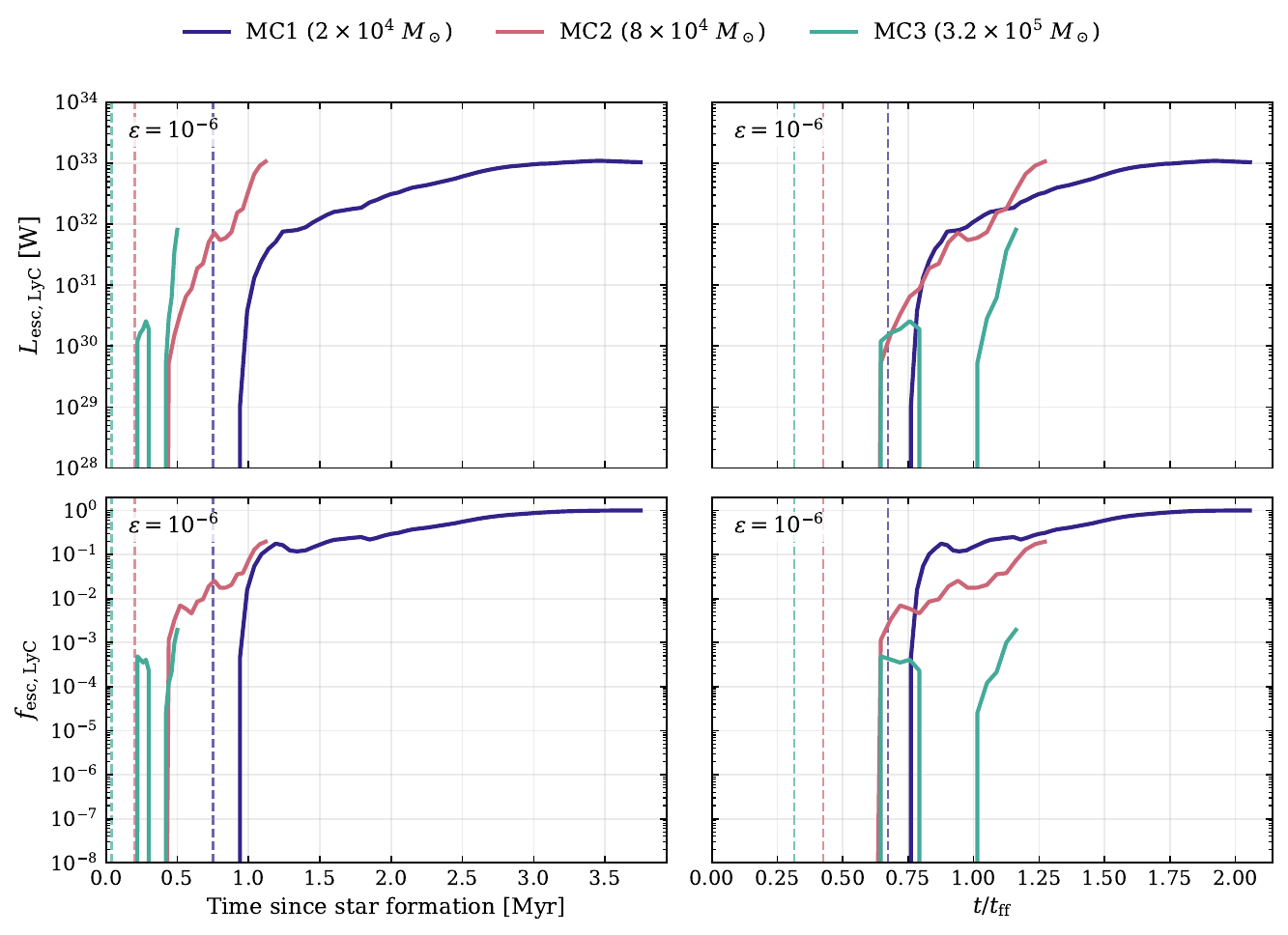}
    \caption{Same as Figure \ref{fig:f_LyC1} but for clouds MC1, MC2, MC3. In Suite 2, stars more massive than $13\,M_{\odot}$ produce radiation feedback. However, coincidentally, the first $>20\,M_{\odot}$ star is also the first $>13\,M_{\odot}$ star in all three clouds in Suite 2.}
    \label{fig:f_LyC2}
\end{figure*}

The full picture, however, is more complicated when we consider how $f_{\rm esc,LyC}$ and $L_{\rm esc,LyC}$ evolve over time, which is shown in Figures \ref{fig:f_LyC1} and \ref{fig:f_LyC2}. The left panels show how these quantities evolve as a function of time after star formation, while the right panels show how they evolve as a function of $t/t_{\rm ff}$, when the DGR is $10^{-6}$. The vertical dashed lines represent the time at which the first massive ($>20\,M_{\odot}$) star forms. 

The right panels of Figure \ref{fig:f_LyC1} shows that, among simulations in Suite 1, LyC photons begin to escape earlier, in units of $t_{\rm ff}$, from less massive clusters M4 and M5 (as early as $t \sim 0.7\,t_{\rm ff}$) and latest from the most massive cluster M6 (at $t>1.2\,t_{\rm ff}$). This is consistent with our expectation above. However, the simulations in Suite 2 are not consistent with our expectations: LyC photons begin to escape from MC1 the latest, instead of MC3. The discrepancy between Suite 1 and Suite 2 is discussed at the end of this section. 

The left panels of Figures~\ref{fig:f_LyC1} and~\ref{fig:f_LyC2} show that LyC photons escape from more massive clouds sooner after the onset of star formation in both suites of simulations. This trend is best illustrated by the time elapsed between the onset of star formation and the onset of LyC escape $\Delta t^{\rm LyC}_{\rm SF}$, as summarized in Table \ref{tbl:t_elapsed}. 

The time between star formation and LyC escape, however, is not representative of the gas dispersal timescale, because dispersal only starts when massive stars begin to form, which can be much later than the formation of the first star, as shown in Figures \ref{fig:f_LyC1} and \ref{fig:f_LyC2}. This delay between star formation and massive star formation is more obvious in less massive clouds with longer $t_{\rm ff}$ and slower star formation. 

\begin{figure}
    \centering
    \includegraphics[width=0.98\linewidth]{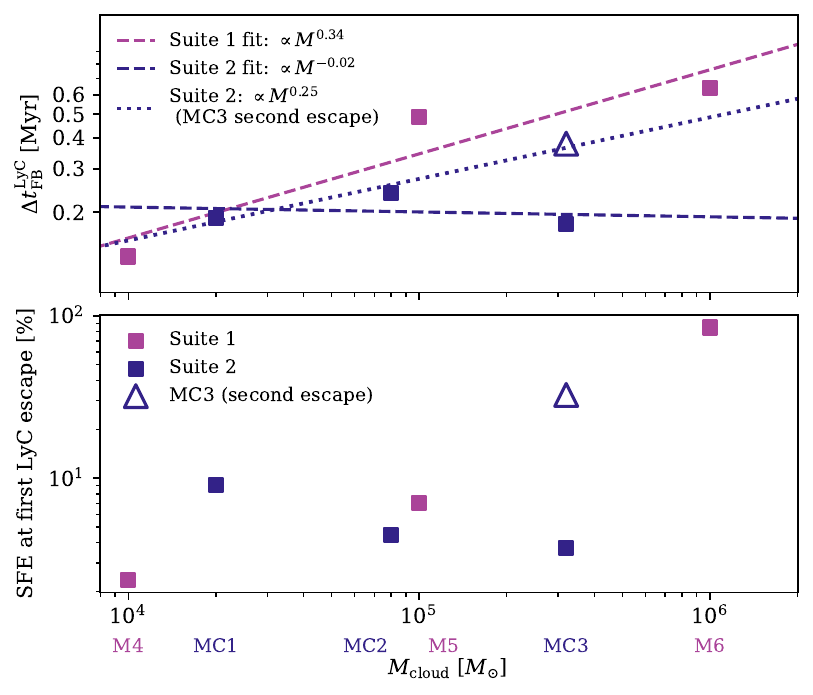}
    \caption{Top: The time elapsed between the formation of the first feedback-producing star and the beginning of LyC escape ($\Delta t^{\rm LyC}_{\rm FB}$) for clouds of different masses. The dashed lines show the best-fit power law for simulations in Suite 1 and 2, respectively. Bottom: The star formation efficiency when LyC photons begin to escape for clouds of different masses. The values when $f_{\rm esc,LyC}$ surpasses $10^{-8}$ the second time is indicated by an empty triangle, and the best-fit power law using that point instead of the first escape is shown in a dotted line. }
    \label{fig:LyC_tdisp}
\end{figure}

We want to understand the timescale for the feedback-driven LyC escape. A proxy for this timescale we calculated is $\Delta t^{\rm LyC}_{\rm FB}$, the time elapsed between the formation of the first feedback-producing star,\footnote{Stars more massive than $20\,M_{\odot}$ and $13\,M_{\odot}$ inject feedback in Suite 1 and Suite 2, respectively, as discussed in Section \ref{sec:caveat}. However, coincidentally, the first $>20\,M_{\odot}$ star is also the first $>13\,M_{\odot}$ star in all three clouds in Suite 2. Thus, the formation of the first feedback-producing star is the formation of the first $>20\,M_{\odot}$ star for both Suites.} and when LyC photons begin to escape. We define the onset of LyC escape as the time when $f_{\rm esc,LyC}$ first exceeds $10^{-8}$, as we observe a sharp transition between negligible escape and $f_{\rm esc,LyC}>10^{-8}$. This quantity is also shown in Table \ref{tbl:t_elapsed} and Figure \ref{fig:LyC_tdisp}, along with the SFE when LyC photons begin to escape. 


Figure \ref{fig:LyC_tdisp} shows that $\Delta t^{\rm LyC}_{\rm FB}$ increases with $M_{\rm cloud}$ for clouds M4, M5 and M6 in Suite 1. The best-fit power law has a slope of $0.34$, which is between the slope of $1/4$ from Eq.~\ref{eq:t_HII} and the prediction of $4/9$ from Eq.~\ref{eq:t_phot}. 
We notice that the star formation efficiency when LyC photons begin to escape also increases with $M_{\rm cloud}$ for simulations in Suite 1. This suggests that the actual power law slope for the $\Delta t^{\rm LyC}_{\rm FB}$--$M_{\rm cloud}$ relation at fixed $\mathrm{SFE}$ may be steeper than $0.34$. However, the newly formed stars have not yet contributed significantly to gas dispersal, and the high $\mathrm{SFE}$ for massive clusters at the onset of LyC escape may not accurately reflect the stellar population responsible for gas dispersal. 
Given the limited number of clouds, we present the scaling to illustrate the overall trend rather than as a precise quantitative empirical relation. 

For Suite 2, at a similar mass, $\Delta t^{\rm LyC}_{\rm FB}$ is overall smaller than Suite 1. This is likely because simulations in Suite 2 are more compact: the initial radius of the cloud is $40\%$ smaller for Suite 2 than Suite 1. As shown in Equation (\ref{eq:t_HII}), the time it takes for \ion{H}{2} regions to expand to the edge of the cloud increases with cloud radius, even if the clouds have the same mass. 

The more important difference between Suite 1 and Suite 2 is that the relationship between $\Delta t^{\rm LyC}_{\rm FB}$ and $M_{\rm cloud}$ is distinct: there does not seem to be any correlation between the two in Suite 2. 
One argument is that this is because MC3 is special: its LyC escape fraction exceeds $10^{-8}$, drops to nearly zero and then exceeds $10^{-8}$ a second time. Unlike in simulations in Suite 1, stars formed in subclusters in MC3, some of which are initially closer to the surface (see Figure 1 of \citealt{Cournoyer2024} and \citealt{Polak2024}). Initial, local ionization and photoevaporation allows some LyC photons to escape quickly. However, as the stars fall into denser regions of the cloud due to gravity, LyC photons are absorbed more efficiently. The LyC photons then escape a second time, when ionization and photoevaporation occur throughout the cloud. 

If we follow this argument, for MC3, we should set $\Delta t^{\rm LyC}_{\rm FB}$ to be the time elapsed between the formation of massive stars and the second time LyC photons begin to escape, as it is more representative of ionization and photoevaporation throughout the cloud. In that case, we do see that $\Delta t^{\rm LyC}_{\rm FB}$ increases with the mass of the cloud. The power-law slope is 0.25, shallower than Suite 1 and consistent with the slope from the $t_{HII}$ relation (Eq.~\ref{eq:t_HII}) from \citet{Fukushima2018}. 

%

However, treating MC3 as a special case lacks strong justification, since all three clouds in Suite 2 are initialized with the same turbulent velocity spectrum using the same random seed \citep{Cournoyer2024}. There are subclusters within MC1 and MC2 that are close to the cloud surface as well, and stars within those subclusters also gradually fall into the central regions of the cloud. It is likely that only MC3 experiences a notable drop in $f_{\rm esc,LyC}$ and a second episode of LyC escape because it has more gas in the center that absorbs LyC photons efficiently. The first episode of LyC escape therefore should still reflect the timescale for the onset of feedback-driven LyC escape.

Instead, we argue that $\Delta t^{\rm LyC}_{\rm FB}$ being independent of $M_{\rm cloud}$ in Suite 2 can be directly explained by the spatial distribution of stars. 
We propose that the spatial distribution of stars can be roughly divided into two cases, which have different relationships between the timescales for LyC escape and cloud mass:
\begin{itemize}[leftmargin=3em]
    \item[Case A] If there are subclusters of stars that are relatively uniformly distributed across the cloud, ionization and photoevaporation happen in a more homogeneous way. The limiting factor for LyC escape is having enough LyC photons to ionize the remaining gas. The timescale for feedback-driven LyC escape is better estimated using the geometry-independent Equation~(\ref{eq:t_ion}). 
    \item [Case B] If there is only one cluster of stars in the center of the cloud, ionization begins in the center before gradually extending toward larger radii. The limiting factor for LyC escape is then for the ionized regions to reach cloud surface. This is slower than ionizing the same amount of gas in nearby regions. The timescale for feedback-driven LyC escape would then be better estimated by Equations (\ref{eq:t_phot}) and (\ref{eq:t_HII}) that are based on the geometry-dependent expansion of \ion{H}{2} regions.
\end{itemize}
As a result, the timescale for feedback-driven LyC escape is approximately independent of cloud mass for Case A and increases with cloud mass for Case B, and Case B generally exhibits slower photoevaporation than Case A.

We find that Suite 1 is better described by Case B, where stars are concentrated in one large cluster, while Suite 2 is better described by Case A, where stars are dispersed in subclusters. This is evident from the mean distance from the massive ($>20\,M_\odot$) stars to their center of mass $\langle r_{\rm COM} \rangle$. If we compare the clusters with the most stars in each suite, each at their first LyC escape, $\langle r_{\rm COM} \rangle=0.98$ pc for M6 which has an initial radius of 11.7 pc and $\langle r_{\rm COM} \rangle=1.28$ pc for MC3 which has an initial radius of 7 pc. The spatial distribution of massive stars for M6 and MC3 are also shown in Appendix \ref{apx:spatial}, which clearly shows that stars in MC3 are more scattered in subclusters. More substructures are also expected for Suite 2 because the clouds have higher virial parameters \citep{Howard2016}.

This is consistent with our findings concerning the timescale for LyC escape for the two suites. $\Delta t^{\rm LyC}_{\rm FB}$ increases with $M_{\rm cloud}$ for Suite 1 and is almost independent of $M_{\rm cloud}$ for Suite 2. Our interpretation that the spatial distribution of the stars relative to the gas plays a role in gas dispersal is also supported by the recent complementary finding that the density profile of clouds affects the gas dispersal timescale \citep{Teh2026}. 

Interestingly, by counting the number of embedded clusters with detectable photoionization and optically emerged clusters in nearby galaxies, recent observations by \citet{Pedrini2026} suggested that massive clusters emerge at optical wavelengths sooner after the first signs of ionization, which may serve as a proxy for the formation of the first massive stars. If we consider optical emergence to be a proxy for LyC escape, this result would suggest that $\Delta t^{\rm LyC}_{\rm FB}$ decreases with increasing $M_{\rm cloud}$, which contrasts with the trend found in our simulations. However, our results also provide a possible explanation: other factors such as the compactness of the clouds and spatial distribution of the stars could modulate the dependence on cloud mass. In addition, our simulated cluster-forming regions may not be representative of typical clusters observed in the local universe by \citealt{Pedrini2026}. There are also uncertainties in determining the optical emergence time through observations, and whether optical emergence is representative of the onset of LyC escape remains uncertain. 

\begin{table}
    \caption{Time elapsed from the formation of the first star ($\Delta t^{\rm LyC}_{\rm SF}$) and of the first feedback-producing massive star($\Delta t^{\rm LyC}_{\rm FB}$) until the LyC escape fraction reaches $10^{-8}$ , and the star formation efficiency ($\mathrm{SFE}$) when the LyC escape fraction reaches $10^{-8}$.}
    \centering
    \begin{tabular}{llccc}
    \toprule
    Suite & Cloud
    & $\Delta t^{\rm LyC}_{\rm SF}$ [Myr]
    & $\Delta t^{\rm LyC}_{\rm FB}$ [Myr] 
    & $\mathrm{SFE}$ [$\%$]\\
    \midrule
    Suite 1 
      & M4 & 0.964 & 0.132 & 2.36\\
      & M5 & 0.678 & 0.488 & 7.02\\
      & M6 & 0.647 & 0.638 & 84.82\\
    \addlinespace
    Suite 2
      & MC1 & 0.940 & 0.190 & 9.06\\
      & MC2 & 0.440 & 0.239 & 4.48\\
      & MC3 & 0.220 (0.420) & 0.180 (0.380) & 3.73 (32.6)\\
    \bottomrule
    \end{tabular}
    \label{tbl:t_elapsed}
\vspace{1mm}
\parbox{\linewidth}{
\footnotesize
\textit{Note.} The LyC escape fraction of MC3 reaches $10^{-8}$, drops to nearly zero and then reaches $10^{-8}$ the second time. The values in the bracket are the values when MC3 reaches $10^{-8}$ the second time. 
}
\end{table}


\subsection{Impact of runaway stars}
\label{sec:runaway}

\begin{figure}
    \centering
    \includegraphics[width=0.98\linewidth]{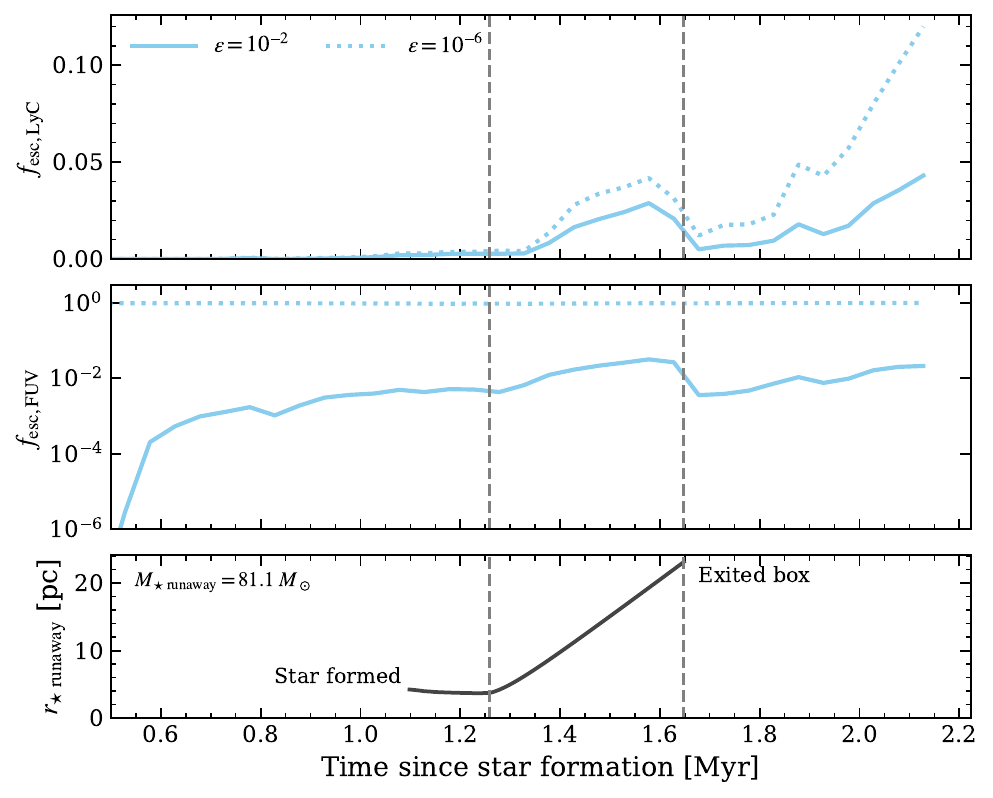}
    \caption{Top: Evolution of $f_{\rm esc,LyC}$ for M5 over time, when $\varepsilon=10^{-2}$ and $\varepsilon=10^{-6}$. Middle: Evolution of $f_{\rm esc,FUV}$ for M5 over time. Bottom: Distance between the massive runaway star and the center of the simulation box ($r_{\ast\,\rm runaway}$). Vertical dashed lines show when $r_{\ast\,\rm runaway}$ is at minimum and maximum. }
    \label{fig:M5_runaway}
\end{figure}

The top and middle panels of Figure \ref{fig:M5_runaway} show the evolution of $f_{\rm esc,LyC}$ and $f_{\rm esc,FUV}$ for M5. Notably, there is an abrupt rise in $f_{\rm esc,FUV}$ when $\varepsilon=10^{-2}$ and a rise in $f_{\rm esc,LyC}$ for all DGRs, which are concurrent in time. We found that this abrupt increase is caused by a single massive ($81.1\,M_\odot$) runaway star. The bottom panel of Figure \ref{fig:M5_runaway} shows the distance from this massive runaway star to the center of the simulation box $r_{\ast\,\rm runaway}$ over time. 

This star forms at about 4.2 pc away from the center of the simulation box. It falls towards the center of the cloud due to gravity from the other stars. At about 1.25 Myr after star formation, when $r_{\ast\,\rm runaway}=3.2$ pc, it is accelerated to \SI{60.9}{km/s}, which is much faster than the escape velocity of M5, in a two-body interaction and is ejected from the cloud. As it moves out of the box, the gas column density between it and any observer, except in the direction opposite of its motion, decreases. Absorption is less significant for LyC photons and possibly FUV photons (if there was strong absorption before, e.g., when $\varepsilon=10^{-2}$). As a result, $f_{\rm esc,LyC}$ and $f_{\rm esc,FUV}$ increase until they reach the maximum when the star fully leaves the cloud. 

When the runaway star leaves the simulation box at around 1.65 Myr after star formation, there is an artificial decrease in $f_{\rm esc,LyC}$ and $f_{\rm esc,FUV}$. In reality, the escaped luminosity would continue to increase, as the runaway star would still be in the field of view. 

Massive runaway stars are also present in more massive clouds. In M6, entire subclusters are ejected as runaway stars after falling into the central potential \citep{Polak2024b}. We do not see an obvious bump in $f_{\rm esc,FUV}$ or $f_{\rm esc,LyC}$ for M6 because the massive runaway stars in the subcluster are still embedded in gas in the last available snapshot. If we continue the simulation, we would eventually expect a notable increase in $f_{\rm esc,FUV}$ and $f_{\rm esc,LyC}$ when these stars leave the cloud. 

Massive runaway stars are prevalent in star clusters. Observationally, it has been estimated that $15$--$30\%$ of massive stars become runaway stars \citep{Castrillo2023, Garcia2026}. Notably, \citet{Stoop2024} found that $23$--$33\%$ of $>60\,M_\odot$ stars in the young star cluster R136 are ejected, some of which were ejected during and shortly after the formation of the cluster. Since these stars, like the runaway stars found in M5 and M6, are ejected when the star clusters are still embedded, they could have an important impact on the LyC escape. 

In M5, in the first 1 Myr after star formation, only $\sim 1\%$ (one) of the massive ($>20\,M_\odot$) stars is ejected. We thus conclude that our simulations underestimate the number of runaway stars, likely because they begin with spherical clouds and isotropic turbulence as initial conditions. In reality, clouds are more filamentary~\citep[see, e.g.,][and references therein]{Heyer2015} and should allow more subcluster ejections \citep{Polak2024b}. 
Our results suggest that massive runaway stars, when simulated accurately, could be important for early LyC photon escape. In the very early universe, they could be one of the first objects that drive reionization of baryons.

\subsection{Comparison with JWST observations}
\label{sec:obs}

\begin{figure*}[!t]
    \centering
    \includegraphics[width=0.9\linewidth]{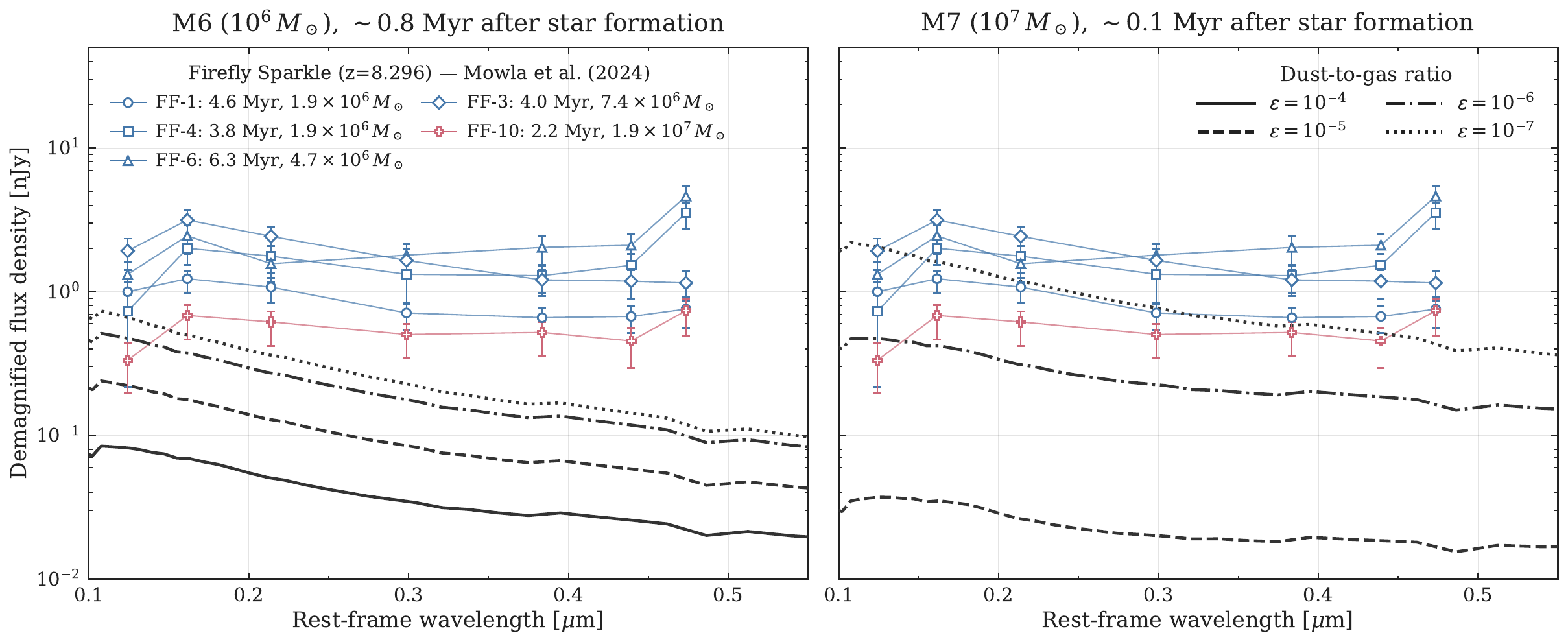}
    \caption{The demagnified flux density of the observed star clusters in the Firefly Sparkle ($z=8.296$, \citealt{Mowla2024}) at rest-frame wavelengths, compared to the simulated clusters M6 (left panel) and M7 (right panel). The age and mass of each of the observed star clusters estimated by \citet{Mowla2024} are shown in the legend. The data points are colored based on the estimated mass of the cluster, with $10^6\leq M_\ast/M_\odot < 10^7$ in blue and $M_\ast/M_\odot>10^7$ in red. Black lines indicate the flux density of the simulated clusters, corrected for distance and redshift, and different line styles represent different adopted DGRs. The simulated cluster M6 has $M_{\rm cloud}=10^6\,M_\odot$ and is at $\sim0.8$ Myr after the onset of star formation, while M7 has $M_{\rm cloud}=10^7\,M_\odot$ and is $\sim0.1$ Myr after the onset of star formation. Star formation is ongoing in both M6 and M7. }
    \label{fig:firefly}

    \vspace{5mm}

    \centering
    \includegraphics[width=0.9\linewidth]{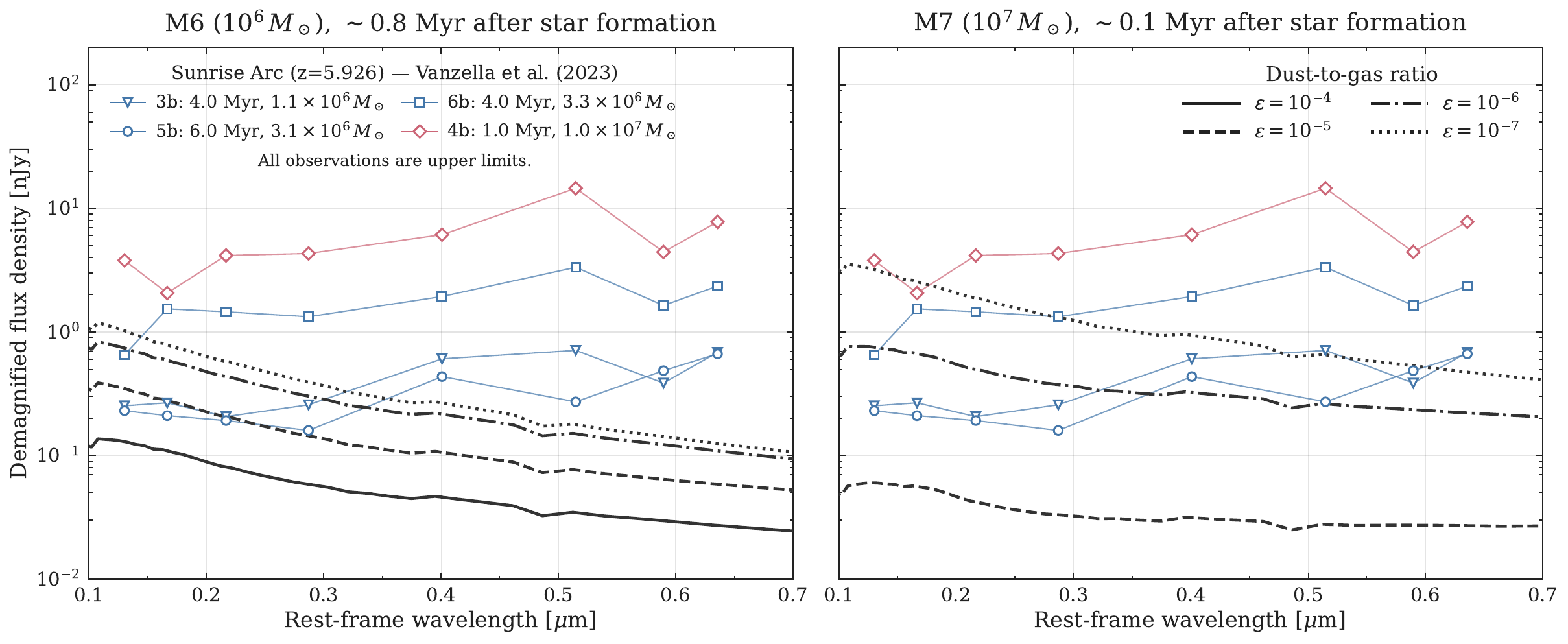}
    \caption{Similar to Figure \ref{fig:firefly}, but for the observed star clusters in the Sunrise Arc ($z=5.926$, \citealt{Vanzella2023, Scofield2025}). There are only lower limits for the magnification factor due to lensing, so the flux densities of the observed clusters are upper limits. }
    \label{fig:sunrise}
\end{figure*}

Recent JWST observations of the Cosmic Gems, a highly magnified galaxy at redshift $z=9.625$, have identified massive ($\sim10^6\,M_\odot$) star clusters with extremely high stellar surface densities \citep{Adamo2024, Messa2026}. These star clusters were formed at least as early as 500--600 Myr after the Big Bang and could play an important role in driving reionization of the early universe. In this section, we compare our simulations with observations to assess whether star cluster formation in TORCH simulations can reproduce the observed properties of star clusters at high redshift and the corresponding implications. 

Our simulations included two massive clusters, M6 and M7. 
Due to the large number of stars, these simulations are computationally expensive, and the clusters remain young at the end of our simulations. The last available snapshot is 0.8 Myr after the onset of star formation for M6, and 0.1 Myr after the onset of star formation for M7. The star formation efficiency at that snapshot is $\sim 89\%$ for M6 and  $\sim 40\%$ for M7. The stellar masses of M6 and M7 are thus $8.9\times10^{5}$ and $4.1 \times10^{6}\,M_\odot$, respectively, which is comparable to the observed high-redshift clusters. Star formation activity is expected to continue and to at least double the number of stars in M7, as the simulation continues.  

To compare with our simulations, we chose star clusters with relatively young inferred ages in two high-redshift galaxies, the Firefly Sparkle at $z=8.296$ and the Sunrise Arc at $z=5.926$ \citep{Mowla2024, Vanzella2023, Scofield2025}. Figures \ref{fig:firefly} and \ref{fig:sunrise} show the SEDs of the observed clusters in these two galaxies and the simulated clusters M6 and M7. The observed star clusters are magnified by gravitational lensing, so we have demagnified their flux densities using the published magnification factor. The observed flux densities of the Sunrise Arc are upper limits, since the magnification factor only has lower limits \citep{Vanzella2023}. The observed wavelength is corrected for redshift to the rest-frame wavelength. We derived the flux densities of the simulated star clusters from the SEDs computed with POLARIS. We assume a stellar metallicity of $Z= 0.01\,Z_\odot$ in POLARIS, which is broadly consistent with the metallicity estimated for the Firefly Sparkle and the Sunrise Arc \citep{Mowla2024, Vanzella2023}. They are then corrected for the luminosity distance and the redshift (accounting for the narrowing of frequency intervals). To account for the fact that our post-processing only includes $>20\,M_\odot$ stars, we also corrected the SEDs to account for the fraction of flux contributed by $<20\,M_\odot$ stars (see more in Appendix \ref{apx:flux_recover}).

The figures show that the SEDs of the simulated clusters are broadly consistent with the observed clusters when the DGR is sufficiently low. In Figure \ref{fig:firefly}, the SEDs of the observed clusters in the Firefly Sparkle, which have estimated masses of $10^6$--$10^7\,M_\odot$, are between the SEDs of M6 and M7, if the DGR adopted is $10^{-5}$--$10^{-7}$. In Figure \ref{fig:sunrise}, the SEDs of M6 and M7 are mostly below the upper limits for the observed clusters in the Sunrise Arc, even when the DGR is as low as $10^{-7}$. 

The DGR of low-metallicity galaxies is poorly constrained observationally. However, since dust growth becomes increasingly ineffective at low metallicity, most models suggest that for galaxies with $Z\sim0.01\,Z_\odot$, the DGR can be $10^{-5}$--$10^{-6}$ and even lower \citep{RemyRuyer2014, DeVis2019, Hamanowicz2024, Park2024}. Star clusters in high-redshift, low-metallicity galaxies may thus have DGR as low as $10^{-6}$. 

The flux densities of the simulated clusters are effectively lower limits for two reasons. First, M7 is expected to continue actively forming stars, which should at least double the number of stars and its luminosity. 
Second, the star clusters in M6 and M7 are still embedded in their natal clouds. Gas dispersal is expected to continue for the next $\sim1$ Myr, which should also remove dust that absorbs FUV photons. Therefore, the DGR required to reproduce the observed clusters in Figures~\ref{fig:firefly} and~\ref{fig:sunrise} may be lower limits. 

The slope of the SEDs is different between the observation and simulation, especially at optical wavelengths. This can mostly be attributed to nebular emission lines (e.g., [\ion{O}{3}], \citealt{Mowla2024, Vanzella2023}), Raman scattering of UV photons \citep{Chang2026}, and potential foreground contamination, none of which are included in our simulations or post-processing. 

The age estimated from \citet{Mowla2024} and \citet{Vanzella2023} is based on the Binary Population and Spectral Synthesis (BPASS, \citealt{Stanway2018}) models, assuming one single burst of star formation. For very young star clusters, the age estimated from a single stellar population is subject to large uncertainties. 

Our results suggest that it is possible to observe embedded massive star clusters in high-redshift galaxies, and that the observed clusters in the Firefly Sparkle and the Sunrise Arc could still be embedded or partially embedded in dust-poor natal clouds. However, due to degeneracies between stellar mass, cluster age, gas fraction, and DGR, we cannot robustly constrain any specific property of the observed clusters.
Notably, strong nebular line emission is observed from star clusters in both galaxies, indicating the presence of ionized gas. One explanation is that the gas is part of the natal cloud and is ionized by radiation from the massive stars in the clusters. 
Future work should predict nebular emission lines from embedded star clusters and compare them with the observed emission lines to assess whether these clusters are actually embedded. 

\section{Discussion}
\subsection{Comparison to previous work}
\label{sec:compare}

Several previous studies have investigated the escape of LyC radiation from star clusters in simulations \citep{Howard2018, Kim2019, Kimm2019, He2020, Menon2025}. Most previous simulations used sink particles and did not resolve individual massive stars \citep{Howard2018, Kim2019, Menon2025}. \citet{He2020} models UV radiation feedback and the lifetime of individual massive stars by assuming that each sink fragments into multiple stars \citep{He2019}. The spatial distribution of stars and stellar dynamics, however, is only resolved on the level of sink particles. 

In contrast, in TORCH, individual star particles form through a sampling of the IMF from sink particles \citep{Wall2019}. Their subsequent N-body dynamics is then explicitly computed using \texttt{PETAR}. Our results therefore more accurately consider how the spatial distribution of stars and stellar dynamics could contribute to escape of UV radiation. In Section \ref{sec:runaway}, we saw that massive runaway stars ejected by gravitational interactions are able to increase the total FUV and LyC escape fraction of young, embedded star clusters. In Section \ref{sec:f_LyC}, we discussed how the spatial distribution of stars affects the dependence of LyC escape timescale on cloud mass. 

Our results are consistent with most previous work in finding that $f_{\rm esc,LyC}$ at a few free-fall times decreases with cloud mass \citep{Kim2019, Kimm2019, He2019}. Notably, \citet{Howard2018} found  $10^{5}\,M_\odot$ clusters to have higher $f_{\rm esc,LyC}$ than $10^{4}\,M_\odot$ or $10^{6}\,M_\odot$ clusters at $t \sim t_{\rm ff}$. This, however, is likely due to the fact that their sink particles only radiate when the stellar population they represent exceeds a certain mass threshold, resulting in an underestimation of the radiation produced by less massive star clusters. 

\citet{He2020} found the typical timescale over which $f_{\rm esc,LyC}$ increases from being negligible to unity can be approximated as:
\begin{equation}
\label{eq:t_He2020}
    t_{\rm esc, He2020} \approx 21 \, t_{\rm cr} \propto m_{\rm gas}^{1/3} \bar{n}_{\rm gas}^{-1/3},
\end{equation}
where $t_{\rm cr}$ is the sound crossing time, $m_{\rm gas}$ is the gas mass and $\bar{n}_{\rm gas}$ is the mean gas number density. 

Although our simulations of the most massive clusters do not yet reach the stage that $f_{\rm esc,LyC}$ approaches 1, we can consider $t_{\rm esc, He2020}$ to be a proxy for $\Delta t^{\rm LyC}_{\rm FB}$, as they both represent the timescale over which feedback operates to allow the escape of LyC photons. For each suite of our simulations, the different clouds have the same radius, and $m_{\rm gas} \propto \bar{n}_{\rm gas} \propto M_{\rm cloud}$. As a result, they should have the same $t_{\rm esc, He2020}$ or $\Delta t^{\rm LyC}_{\rm FB}$. This is consistent with Suite 2 of our simulation, where $\Delta t^{\rm LyC}_{\rm FB}$ is approximately the same for MC1, MC2, and MC3, but not Suite 1. We believe that this is because \citet{He2020} uses sink particles, which are relatively scattered \citep[see Figure 1 of ][]{He2020}. The spatial distribution of stars in their simulations is similar to Suite 2 of our simulations (Case A in Section~\ref{sec:lyc_time}) but different from Suite 1. The empirical relation derived by \citet{He2020} thus only applies to Suite 2. 

\citet{Menon2025} computed $f_{\rm esc,LyC}$ for clouds of the same mass but with varying gas surface density (and thus radius). They found that the time at which an instantaneous $f_{\rm esc,LyC}$ of 20$\%$ is achieved ($t_{\rm esc, 0.2,\,M25}$) decreases with increasing surface density (and decreasing radius). It is difficult to determine if faster LyC escape in the more compact clouds are due to faster photoevaporation (as indicated by Eq.\ \ref{eq:t_HII}) or faster star formation, as $t_{\rm ff}$ decreases with radius when the mass is held fixed. Nevertheless, this result supports the idea that LyC escape is faster for more compact clouds. This is consistent with our results that more compact clouds in Suite 2 overall have smaller $\Delta t^{\rm LyC}_{\rm FB}$ compared to less compact clouds in Suite 1, although modulation due to the spatial distribution of stars can also be important in our case. 


\subsection{Implications for reionization}
\label{sec:reion}

As discussed in Section \ref{sec:intro}, there is not yet a consensus on what physical conditions primarily govern the LyC escape process. 
Our results about $f_{\rm esc,LyC}$ presented in Section \ref{sec:res} found three important factors that modulate the LyC escape process on the cloud scale: initial mass and compactness of the cloud, the spatial distribution of the stars, and the dynamical interactions between the stars.
In particular, our results suggest that LyC escape will happen more quickly, or the $f_{\rm esc,LyC}$ of star clusters will be higher, if the star clusters:
\begin{itemize}
    \item are formed in massive and compact clouds;
    \item have scattered subclusters;
    \item eject a large number of massive runaway stars. 
\end{itemize}
Massive and compact clouds have shorter $t_{\rm ff}$, so that star formation happens on a quicker timescale. Being compact and having scattered subclusters throughout the cloud makes gas dispersal and photoevaporation faster. LyC photons from massive runaway stars ejected from the star clusters are not absorbed by gas in the natal clouds. 

Massive ($\gtrsim 10^6\,M_\odot$) star clusters in high-redshift galaxies observed by JWST have been estimated to have radii of a few parsecs \citep{Vanzella2023, Adamo2024, Mowla2024}, which is comparable to the size of the clusters in our simulations. In Section \ref{sec:obs}, we have also shown that the observed SEDs are consistent with the SEDs of the massive simulated clusters for DGRs of $10^{-5}$--$10^{-7}$ if they are embedded (and higher otherwise). This suggests that massive compact star clusters are potentially important contributors to cosmic reionization. 
However, current observations cannot resolve substructure within observed star clusters. As star clusters evolve, subclusters formed initially will assemble into one main cluster. Individual runaway stars and even runaway subclusters also cannot be identified observationally. Thus, the contribution of substructures within clusters and runaway stars to early cosmic reionization remains hypothetical.

The sensitivity of the timescale for LyC escape to the various properties of the clouds and the star clusters may help explain the large variations in $f_{\rm esc,LyC}$ of galaxies inferred from observations \citep{Choustikov2024, Mascia2024, Saxena2024,Gazagnes2025, Giovinazzo2026, Marques-Chaves2026}. 
At a given time, star clusters in different galaxies may have different physical properties and thus be at different stages in their evolution, resulting in different $f_{\rm esc,LyC}$. Since the $f_{\rm esc,LyC}$ of galaxies is sensitive to the cloud-scale $f_{\rm esc,LyC}$ \citep{Ma2015, Paardekooper2015, Ma2020, Kostyuk2023}, the large variations in LyC escape from individual star clusters likely contribute to a large scatter in the $f_{\rm esc,LyC}$ of galaxies. 
We also find that when massive and compact clusters are still embedded in their natal clouds, LyC escape happens anisotropically, in small channels (see Appendix \ref{apx:mollweide}). Observations of galaxies at similar evolutionary stages but at different angles could thus also yield very different apparent values of $f_{\rm esc,LyC}$.

\begin{figure}
    \centering
    \includegraphics[width=0.98\linewidth]{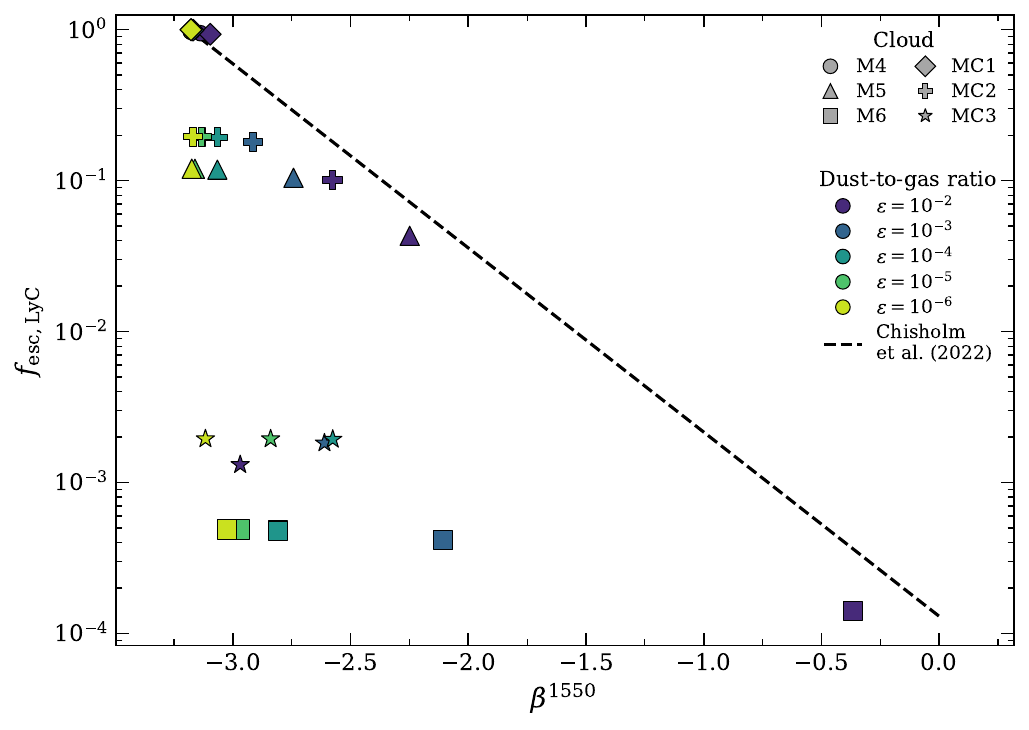}
    \caption{The LyC escape fraction $f_{\rm esc,LyC}$ and the slope of the 130--180 nm FUV stellar continuum $\beta^{1550}$ for the last available snapshots of different simulated clouds (indicated by markers). Different adopted DGRs are indicated by different colors. The black dashed line shows the empirical relation calibrated to low-redshift galaxies by \citet{Chisholm2022}.}
    \label{fig:beta_FUV}
\end{figure}

As discussed in Section \ref{sec:intro}, since LyC photons cannot be directly observed, any estimate of $f_{\rm esc,LyC}$ has to rely on FUV observations. One widely used empirical relation is that between the slope of the 130--180 nm FUV stellar continuum $\beta^{1550}$ and the $f_{\rm esc,LyC}$, calibrated to low-redshift galaxies \citep{Chisholm2022}. 

Figure \ref{fig:beta_FUV} shows the $f_{\rm esc,LyC}$--$\beta^{1550}$ relation for the last available snapshot of our various simulated clouds at different DGRs. Our results are consistent with \citet{Chisholm2022} for clouds where gas is mostly dispersed (less massive clouds such as M4 and MC1) at all DGRs and for massive, still embedded clusters (e.g., M5, M6, and MC2) at $\varepsilon=10^{-2}$. However, for gas-rich, still embedded clusters with low DGRs, the empirical relation of \citet{Chisholm2022} overestimates $f_{\rm esc,LyC}$ by several orders of magnitude. This is because absorption of LyC photons is dominated by gas, which is independent of DGR, while the FUV spectrum is mostly determined by dust attenuation, which depends on DGR. 

As discussed in Section \ref{sec:obs}, metal-poor galaxies are expected to have low DGRs and high-redshift galaxies are indeed observed to be metal-poor. Our results thus suggest that the empirical relation between $f_{\rm esc,LyC}$ and $\beta^{1550}$ could overestimate the $f_{\rm esc,LyC}$ for high-redshift galaxies, if they are rich in gas. This is consistent with recent results from \citet{Choustikov2026}, which found that the empirical relation from \citet{Chisholm2022} overestimates $f_{\rm esc,LyC}$ of galaxies in the first 5--10 Myr, when the galaxies are likely still rich in gas. This result also provides an explanation for \citet{Munoz2024}. They argued that recent JWST observations of high-redshift galaxies suggest that LyC photons from these galaxies would reionize the universe too quickly, using $f_{\rm esc,LyC}$ obtained with the empirical relation from \citet{Chisholm2022}. 

A few caveats need to be considered for this interpretation. The UV slope $\beta^{1550}$ we computed does not consider nebular line emission, which could bias our results. The LyC escape fraction we computed is only for the natal clouds of star clusters and does not consider absorption by the larger-scale interstellar medium, while the empirical relation from \citet{Chisholm2022} is for entire galaxies. Although no firm conclusion can be drawn about whether $f_{\rm esc,LyC}$ is overestimated in a particular study such as \citet{Munoz2024}, our results highlight the importance of taking into account the DGR when interpreting JWST observations.

\subsection{Caveats}
\label{sec:caveat}

Due to limitations in computation time and feasibility, we make certain choices in our analysis that could bias our results.
One caveat is that the TORCH simulations use solar metallicity for the gas and the stars and Milky-Way DGRs. We set the stellar metallicity to $Z=0.01\,Z_\odot$ and vary the DGR only during post-processing. A potential concern with this approach is that the gas distribution could be different if the metallicity and DGRs were altered. However, we argue that this may not be the case. Our clusters are young, and no supernova explosion has yet occurred in the massive clusters. Gas distribution and properties are primarily shaped by radiative feedback from the massive stars, as stellar winds inject much less energy \citep{Dale2014, Polak2024}. While FUV photons also contribute to radiative feedback through photoelectric heating, photoionization due to LyC photons is expected to dominate the evolution in gas distribution and dynamics, particularly in compact clouds \citep{Baczynski2015, Peters2017, Haid2019, Fukushima2022, Rathjen2025}.

Recent stellar models have shown that the ionizing photon flux changes by only roughly $4\%$ when the stellar metallicity is changed from $Z=0.02$ to $Z=0.0$ in the first 2 Myr \citep{Hawcroft2025}. This difference indeed grows at later times, especially for photons with energy greater than $\sim 54$ eV \citep{Klessen2023}. This may affect the less massive clouds M4 and MC1, but FUV and LyC escape fractions already approach unity 2 Myr after star formation in these two clouds. Dust absorption is stronger at the higher DGR of the Milky Way, which suggests that radiative feedback is underestimated in our simulations relative to low-metallicity galaxies. However, as discussed in Section \ref{sec:f_LyC}, absorption of LyC photons is dominated by gas. Dust absorption of LyC photons is only important during an intermediate phase during which gas is mostly but not entirely dispersed. Therefore, our main conclusions should be relatively robust. Nevertheless, the DGR also affects gas cooling and heating by FUV photons, which can play a role in shaping the gas structures. Although likely secondary to photoevaporation driven by LyC photons, their impacts should be investigated in future simulations. 

Another important assumption that goes into our post-processing is that we assume a fixed DGR for all cells where dust has not sputtered. This relies on the assumption that dust is well coupled to the gas, and, as gas distribution changes, the dust distribution changes accordingly. We neglect dust sublimation due to radiation as the dust sublimation radius \citep{Monnier2002} is smaller than the spatial resolution of the simulation. Radiation pressure could lead to dust drift and cause the DGR to vary spatially, although significant variations should be within $\sim 1$ pc around the massive star \citep{Akimkin2017, Ishiki2018}. This could make the escape of FUV photons easier than what we have assumed, especially when gas is not fully dispersed. 

A further caveat concerns the dust cross sections. We adopted different dust absorption cross sections for our two models. In the ray-tracing code, we adopted the same cross sections as those used in TORCH. In POLARIS, we adopted the wavelength-dependent cross sections from the THEMIS model, which are greater than the TORCH cross sections by a factor of a few. As a result, dust absorption is less efficient in the ray-tracing code. 
We only compare our FUV and LyC results to each other in Figure \ref{fig:beta_FUV}. Dust absorption being less efficient in the ray-tracing code suggests that the values of $f_{\rm esc,LyC}$ in Figure \ref{fig:beta_FUV} are upper limits, which would only strengthen our conclusion instead of undermining it. 
While we know that the dust attenuation law can vary with redshift and across galaxies \citep{Markov2025}, the actual absorption cross sections are very poorly constrained for the high-redshift universe. It is uncertain which adopted absorption cross sections are more accurate and if either of the two is representative of dust in the high-redshift universe. However, since the DGRs are varied by orders of magnitude, uncertainties in cross sections should not affect our main conclusions concerning DGRs.

There are other differences between POLARIS and the ray-tracing code. We recompute the spectra of the massive stars for POLARIS but adopt the LyC luminosities output by TORCH for our ray-tracing code. 
Although this has no notable effect on the escape fractions, any comparison between the escaped luminosities from the two methods needs to take this into consideration. 
The ray-tracing code also computes the escape fraction at a smaller radius compared to our choice in POLARIS. We have shown that this has a small effect on the total escape fractions. The two methods use a different number of detectors to derive the total escape fraction. A convergence test has found that the number of detectors used with each method is sufficient to robustly derive the total escape fraction. The Mollweide projection map of escape fraction shown in Appendix~\ref{apx:mollweide}, however, has not fully converged with respect to the number of detectors, as gas column density continues to vary on smaller angular scales. 

We also neglected absorption by helium in our ray-tracing code. Consequently, the LyC escape fractions we computed represent upper limits for photons with energies above the helium ionization energy of 24.6 eV. Although these photons are less numerous than lower-energy LyC photons, their contribution to the total LyC escape fraction should be quantified in future studies. 

Some choices are made in the TORCH simulations that could potentially affect our results. Only stars more massive than $20\,M_\odot$ and $13\,M_\odot$ inject feedback in Suite 1 and Suite 2 of our simulations, respectively \citep{Polak2024, Cournoyer2024}. As discussed in Appendix \ref{apx:flux_recover}, the total flux of LyC photons and feedback from the stars could be underestimated by a few percent because of this. Protostellar jets are not included in the two suites of TORCH simulations used in this paper. Previous work and recent TORCH simulations have shown that protostellar jets can affect star formation efficiency, spatial distribution of stars, and gas dispersal \citep{Federrath2014, Appel2026}. The effect of protostellar jets on the escape of UV photons is characterized in Cournoyer-Cloutier (in prep.). 

The two suites of TORCH simulations differ slightly in their implementations. First, the spatial resolution is 0.3 pc in \citet{Polak2024}, but $\sim$0.14 pc in \citet{Cournoyer2024}. This, combined with the higher virial parameter for those runs, may offer a natural explanation for the higher degree of substructure. In addition, while \citet{Polak2024} agglomerates all stars below $4\,M_\odot$, \citet{Cournoyer2024} samples the IMF down to $0.4\,M_\odot$. Since we only include stars above $20\,M_\odot$ in post-processing and correct for this mass cutoff (see more in Appendix \ref{apx:flux_recover}), this does not substantially affect our results. The minimum mass to inject feedback is $20\,M_\odot$ in \citet{Polak2024} but $13\,M_\odot$ in \citet{Cournoyer2024}. As discussed above, the resulting difference in feedback is modest. 
As discussed in Section \ref{sec:lyc_time}, the first $>20\,M_\odot$ star is also the first $>13\,M_\odot$ star in Suite 2 of our simulations. The difference thus does not affect our conclusion concerning $\Delta t^{\rm LyC}_{\rm FB}$. 
\citet{Cournoyer2024} does include primordial binaries, while \citet{Polak2024} does not. However, we do not find significantly more ejections of massive stars in Suite 2 when the star clusters are very young. Nevertheless, primordial binaries could impact other dynamical processes in star clusters such as mass segregation \citep{LVillarreal2025} and their impacts on the LyC escape fraction remain to be characterized in future studies. 

Although supernova feedback is formally included in our simulations, our simulated massive clusters are too young for it to play a role. Our results are thus primarily about UV escape driven by radiative feedback. 
Each suite of TORCH simulations only has three clouds of different masses. While our results reveal trend with cloud mass, the inferred scaling relations should considered as tentative. Future work could explore a greater range of initial conditions to derive more robust scaling relations and continue the simulations for longer times to understand the effect of supernovae.

\section{Conclusions}
\label{sec:concl}


We find that FUV and LyC photons begin to escape from $10^4$--$10^6\,M_\odot$ clouds within 1 Myr after the onset of star formation.
Through varying the DGR in post-processing, we find strong sensitivity of $f_{\rm esc,FUV}$ to the DGR and heavy modulation by the DGR of the relationship between the $f_{\rm esc,FUV}$ and the cloud mass $M_{\rm cloud}$. On the other hand, the $f_{\rm esc,LyC}$ is relatively insensitive to the DGR, as absorption at LyC wavelengths is dominated by neutral hydrogen gas. 

While our results do not provide a universal value of $f_{\rm esc,LyC}$ for star clusters or star-forming galaxies, nor quantitatively determine their contribution to cosmic reionization, we identify three important factors that modulate the LyC escape process:
\begin{enumerate}
    \item {\em The initial mass and compactness of clouds.} We found that LyC photons escape from massive and compact star clusters more quickly than less massive and compact clouds, primarily due to their faster star formation. 
    \item {\em The spatial concentration of stars.} 
    We found that when stars are in scattered subclusters, LyC photons escape from massive star forming regions more quickly than from a single main cluster. This result is based on the timescale for feedback-driven LyC escape, for which we used the time between the formation of the first massive ($>20\,M_\odot$) star and first LyC escape ($f_{\rm esc,LyC} > 10^{-8}$) as a proxy. When the stars are concentrated in one main cluster, the expansion of \ion{H}{2} regions, which is increasingly difficult for more massive clouds, limits the rate at which ionization and photoevaporation happen. As a result, gas dispersal is relatively slow and takes longer as $M_{\rm cloud}$ increases. When the stars are scattered in subclusters across the cloud, the total number of ionizing photons available per unit mass of gas, which is approximately independent of cloud mass, is the limiting factor. In this case, gas dispersal is relatively quick and the timescale for LyC escape is approximately independent of $M_{\rm cloud}$. 
    \item {\em Runaway stars.} We found that massive runaway stars ejected by dynamical interactions within clusters allow more LyC photons to escape from the cloud more quickly. We were able to identify runaway stars because TORCH simulations, unlike many previous works, resolve the stellar dynamics and feedback of individual stars. Notably, the number of massive runaway stars is still underestimated in our simulations, and they could play an even more important role in reality.  
\end{enumerate}

Since a large fraction of stars should be formed in star clusters in the high-redshift universe \citep[e.g.][]{Adamo2020}, as discussed in Section \ref{sec:intro}, our findings regarding LyC escape from star clusters have important implications for the contribution of star-forming galaxies to cosmic reionization and for interpreting JWST observations. 

Early papers have argued that a LyC escape fraction of $10\%$--$30\%$ is required for cosmic ionization \citep{Bolton2007, Bouwens2011, Finkelstein2012, Robertson2013, Robertson2015}. We find that a combination of the three factors that modulate LyC escape may indeed allow at least $10\%$--$30\%$ LyC photons to escape from star clusters and eventually into the intergalactic medium. 

Our results might also help explain the large scatter in the $f_{\rm esc,LyC}$ inferred from observations \citep[e.g.][]{Choustikov2024, Mascia2024, Saxena2024,Gazagnes2025}. 
The value of $f_{\rm esc,LyC}$ varies significantly depending on the evolutionary stage of star clusters in the galaxies. Anisotropy in LyC escape could also contribute to the observed scatter. 

We also compare our results to recent JWST observations. 
We find that the SEDs of our simulated clusters in the embedded phase ($\lesssim 1$ Myr after star formation) are broadly consistent with SEDs of observed massive star clusters in high-redshift galaxies like the Sunrise Arc and the Firefly Sparkle, if the DGR is $10^{-5}$--$10^{-7}$. Since high-redshift galaxies have low metallicity, which results in DGRs of a similar order of magnitude, our results suggest that we cannot rule out the possibility that the observed clusters are still embedded in their natal clouds. However, due to degeneracies between cloud mass, DGR and cluster age, we cannot draw a firm conclusion. 

We find the relation between the FUV spectrum and the LyC escape fraction to be strongly sensitive to the DGR. We argue that the $f_{\rm esc,LyC}$ can be seriously overestimated for gas-rich systems at high redshift, if we use empirical relations calibrated to low-redshift galaxies, which likely have much higher DGR than their high-redshift counterparts. 

Understanding cosmic reionization requires a more careful understanding of LyC escape at the cloud scale, especially considering the prevalence of star clusters in the high-redshift universe. Future galaxy-scale or cosmological simulations may need to build upon understandings of cloud-scale LyC escape, where stellar dynamics, spatial distribution of stars, the DGR, and the dependence on initial conditions are carefully modeled. Interpretations of FUV observations need to build upon empirical relations where metallicity, the DGR, and other factors that evolve with redshift are accounted for. 

\begin{acknowledgments}
D.W. acknowledges support from the Alexander P. Hixon Fellowship. C.C.-C. is supported by a Postdoctoral Fellowship from the Natural Sciences and Engineering Research Council of Canada (NSERC). M.-M.M.L. acknowledges partial support from NSF grant AST23-07950. E.P.A. and M.-M.M.L. acknowledge support from NASA Astrophysical Theory grant 80NSSC24K0935. S.M.A. is supported by a National Science Foundation Astronomy and Astrophysics Postdoctoral Fellowship, under Award No.\ 24-01740. S.R. and R.S.K. acknowledge financial support from the ERC via Synergy Grant ``ECOGAL'' (project ID 855130) and via the MSCA DN ``StarTrails'' (project ID 101310338). In addition R.S.K. is grateful for funding from DFG and ANR for project ``STARCLUSTERS'' (funding ID KL 1358/22-1). The team in Heidelberg is grateful for computing resources provided by the State of Baden-W\"{u}rttemberg and DFG in bwHPC through grants INST 35/1597-1 FUGG and 455787709 , and also for data storage at SDS@hd funded through grants INST 35/1803-1 FUGG and INST 35/1804-1 LAGG.

The authors used inline suggestions from GitHub Copilot in VS Code during the development of the analysis routines. 
D.W. acknowledges use of ChatGPT (OpenAI 2026) to assist with literature searches, modify existing visualization code for figure formatting and layout, and occasionally suggest word-level alternatives. M.-M.M.L. used Perplexity.ai to assist with literature searches. All output from the AI tools was reviewed and verified by the authors using the tools. 

\end{acknowledgments}

\software{HEALPix \citep{Gorski2005}, \texttt{HEALPY} \citep{Zonca2019}, \texttt{yt} \citep{Turk2011}, \texttt{ASTROPY} \citep{Astropy2013, Astropy2018}, \texttt{MATPLOTLIB} \citep{Hunter2007}, \texttt{SCIPY} \citep{Virtanen2020}, \texttt{NUMPY} \citep{Harris2020}}


\FloatBarrier
\appendix

\begin{figure}[t]
    \centering
    \includegraphics[width=0.7\linewidth]{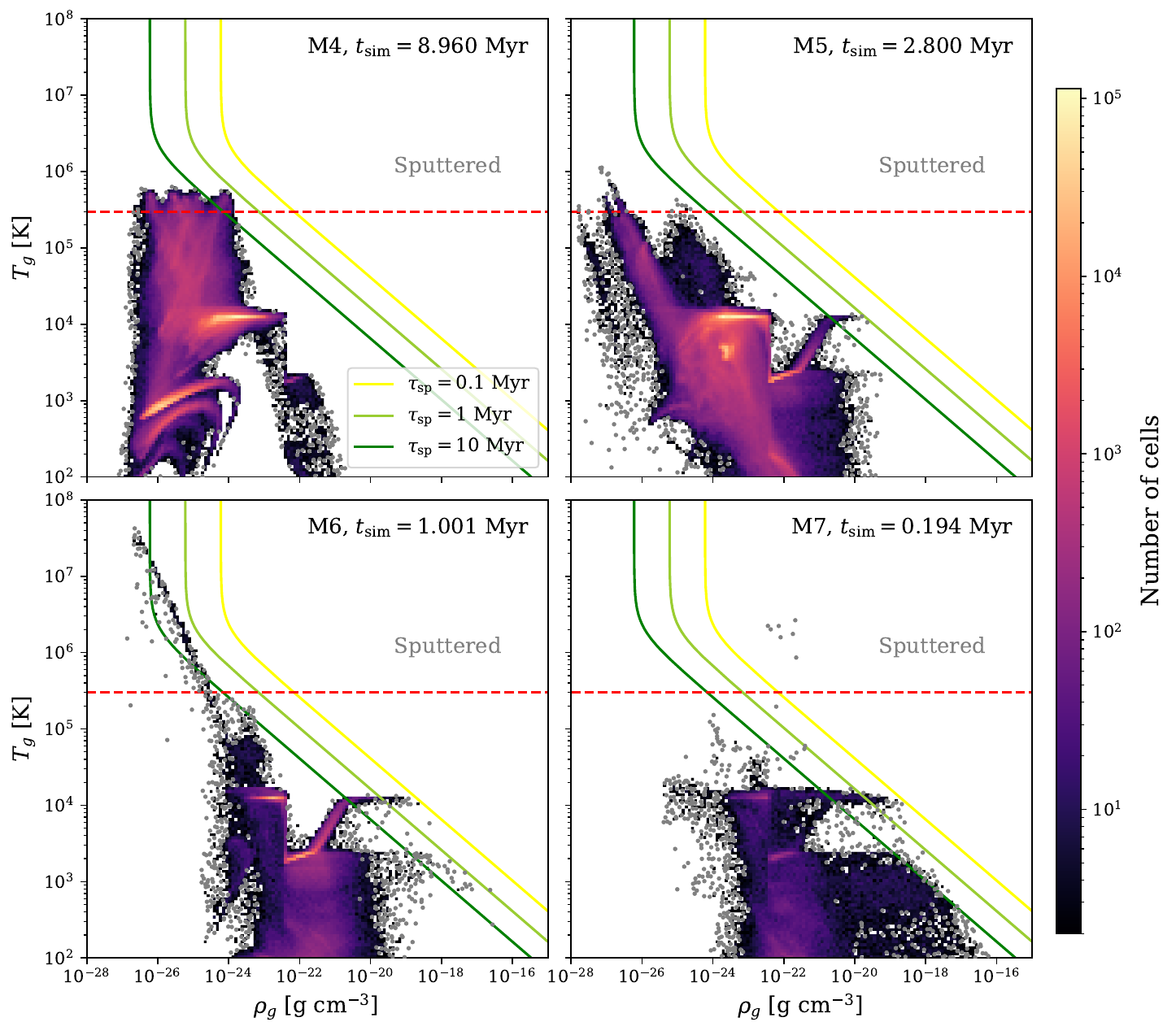}
    \caption{Phase diagram of gas in the last snapshot of simulations in Suite 1. The color scale indicates the number of cells with the density and temperature of that bin, while gray dots indicate bins containing only single cells.
    The solid lines indicate where the sputtering timescale equals 0.1 (yellow), 1 (light green) and 10 Myr (dark green). The sputtering timescale decreases in the top-right direction. The horizontal red dashed line indicates where $T_g = 300,000$ K, which is the temperature above which TORCH considers sputtering to occur in a given grid cell. Surprisingly little sputtering occurs over the first several megayears.}
    \label{fig:phase_sputter}
\end{figure}

\section{Dust sputtering in TORCH simulations}
\label{apx:dust}
As discussed in Section~\ref{sec:POLARIS}, while TORCH simulations assume that dust has sputtered in all cells with gas temperature $T_g \geq 300,000~\rm K$, a more realistic approach would be to consider the dust sputtering timescale given by Equation~(\ref{eq:tau_sp}).

Figure \ref{fig:phase_sputter} shows the phase diagram for gas in different cells in the last snapshot of our TORCH simulations in Suite 1 (M4, M5, M6, and M7 clouds). In the figure, we also plotted contours for the dust sputtering timescale, showing the conditions under which dust sputtering likely has happened. 
We found that the occurrence of dust sputtering is highly sensitive to the gas density: hot ($>300,000~\rm K$) gas may not be dense enough to cause significant dust sputtering, while warm ($\sim 10^{4}\rm~K$) but dense ($\sim 10^{-19}~\mathrm{g~cm}^{-3}$) gas may effectively sputter dust in $\sim1$ Myr. Our simulations suggest that, in clouds hosting early-stage star clusters, dust sputtering is relatively insignificant.

To further understand the impact of dust sputtering on UV escape fraction, we also computed the UV escape fractions for the intermediate-mass cloud M5 using three different dust sputtering treatments: 1) our fiducial treatment using the dust sputtering timescale; 2) the TORCH default treatment using a fixed temperature cutoff; 3) assuming no dust sputtering. 
We found that our fiducial treatment results in a larger FUV and LyC escape fraction compared to a temperature cutoff, as dust sputtering happens in denser gas, which could host more dust and contribute more to UV absorption. However, the absolute difference in FUV and LyC escape fraction (compared to when sputtering is ignored) is $\lesssim 0.1\%$ and the relative difference is $\lesssim 5\%$ for the cloud from the start of the simulation to the last available snapshot. The impact of dust sputtering on UV escape is thus insignificant for early-stage star clusters. 


\section{Flux recovered from agglomerated/truncated stellar populations}
\label{apx:flux_recover}
\begin{figure}
    \centering
    \includegraphics[width=0.6\linewidth]{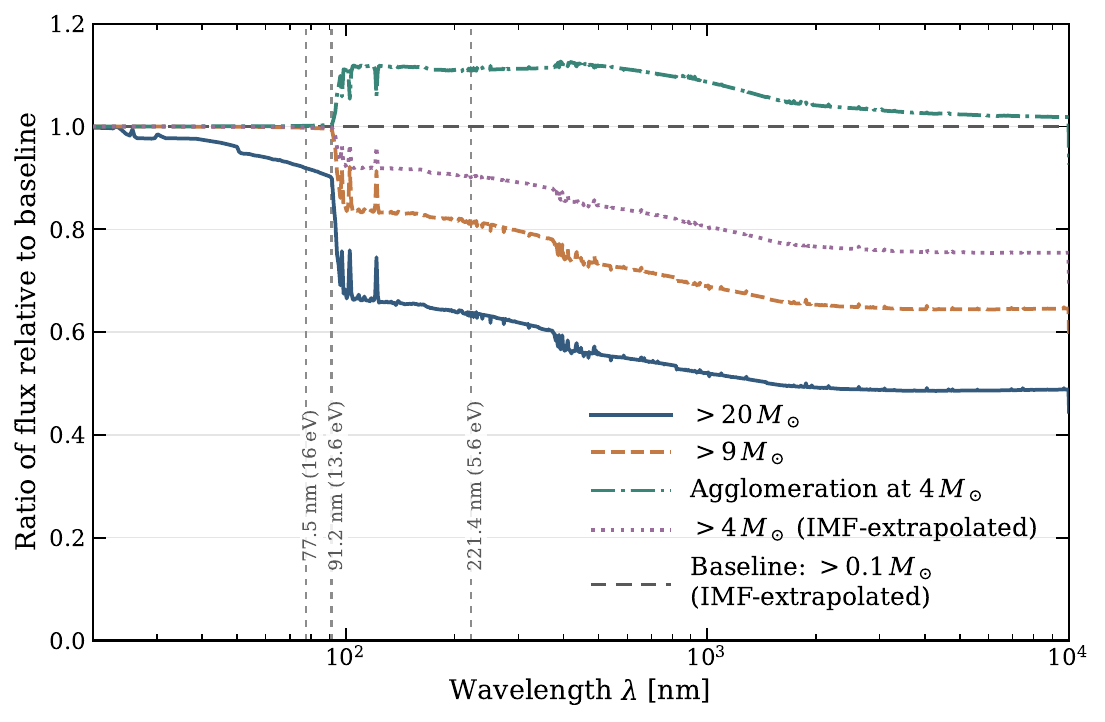}
    \caption{Ratio of flux relative to the baseline for different stellar populations. The baseline is an ideal single stellar population described by IMF in \citet{Kroupa2002}. It is created by extrapolating the stellar population in TORCH simulations for stars above $9\,M_{\odot}$ down to $0.1\,M_{\odot}$. The green line is for the population of all stars in TORCH simulations, where stars below $4\,M_{\odot}$ are agglomerated to stars above $4\,M_{\odot}$. The dark blue and yellow lines are for the stellar population in TORCH simulations, truncated at $20\,M_{\odot}$ and $9\,M_{\odot}$, respectively. The pink dotted line is for the stellar population of the baseline but truncated at $4\,M_{\odot}$. }
    \label{fig:flux_recovered}
\end{figure}

As discussed in Section \ref{sec:method}, to reduce the number of stars for computationally efficiency, we only included stars above $20\,M_{\odot}$ in post-processing. In this Appendix, we examine the effect of this truncation in stellar population and ways to correct it, which are used in Section~\ref{sec:obs}. 

The TORCH simulations in Suite 1 described by \citet{Polak2024} use agglomeration to reduce the number of stars in N-body dynamics. When stars are sampled from an IMF in \citet{Kroupa2002}, stars below $4\,M_{\odot}$ are agglomerated until they are above $4\,M_{\odot}$. As a result, there are more stars with mass between $4$ and $9\,M_{\odot}$ than a population described by the selected IMF and no stars below $4\,M_{\odot}$. 
To recover the true stellar population, we take the TORCH stellar population truncated at $9\,M_{\odot}$ and extrapolate it to $0.1\,M_{\odot}$ using the \citet{Kroupa2002} IMF. This IMF-extrapolated stellar population should be the true stellar population that would be formed in our star clusters. We apply this procedure to the final snapshot of M6, as its large stellar population makes it more representative of the IMF and the effects of agglomeration. 

In Figure \ref{fig:flux_recovered}, we compare the emission from this IMF-extrapolated stellar population (horizontal dashed gray line) with a few truncated stellar populations. The population truncated at $20\,M_{\odot}$ (solid blue line), which is used in our post-processing, is able to recover $60$--$80\%$ of the flux in the FUV band (91.2--221.4 $\mathrm{nm}$) and $\gtrsim 90\%$ in the LyC (or the EUV band in TORCH, 77.5--91.2 $\mathrm{nm}$). We can correct for the truncation in stellar population by dividing the emission from the truncated population with the ratio relative to baseline. We carried out this procedure in Section \ref{sec:obs}, when the absolute luminosity of the simulated clusters are needed to compare with JWST observations.
In other sections, the relative difference between clouds is more important and the correction is not necessary. 

Figure \ref{fig:flux_recovered} also shows the emission from a stellar population truncated at $9\,M_{\odot}$ (dashed orange line). This population of stars is able to recover $\gtrsim 80\%$ of the flux in the FUV and $\sim 99\%$ in the LyC. Except immediately after the onset of star formation where there are very few massive stars, truncating the stellar population at $9\,M_{\odot}$ instead of $20\,M_{\odot}$ has only a small effect on the escape fractions. For example, for the last available snapshot in M6, the relative difference in $f_{\rm esc,FUV}$ is $\lesssim 0.1\%$ between truncating at $9\,M_{\odot}$ and $20\,M_{\odot}$. 
It is thus reasonable for us to only include stars more massive than $20\,M_{\odot}$ in our post-processing throughout the paper.

The effect of agglomeration is also shown in Figure \ref{fig:flux_recovered} (dash-dotted green line). Agglomeration increases the FUV-to-optical luminosity by roughly $10\%$ compared to the IMF-extrapolated stellar population. 

\section{Spatial distribution of massive stars}
\label{apx:spatial}

\begin{figure}[thb]
    \centering
    \includegraphics[width=0.9\linewidth]{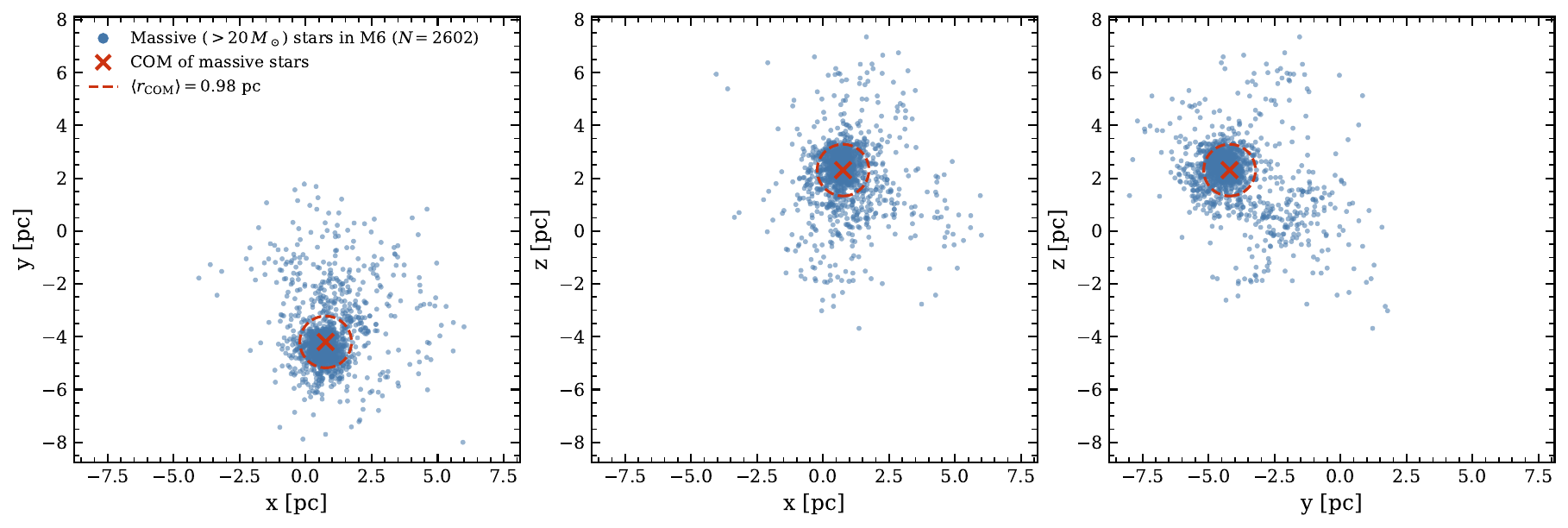}
    \includegraphics[width=0.9\linewidth]{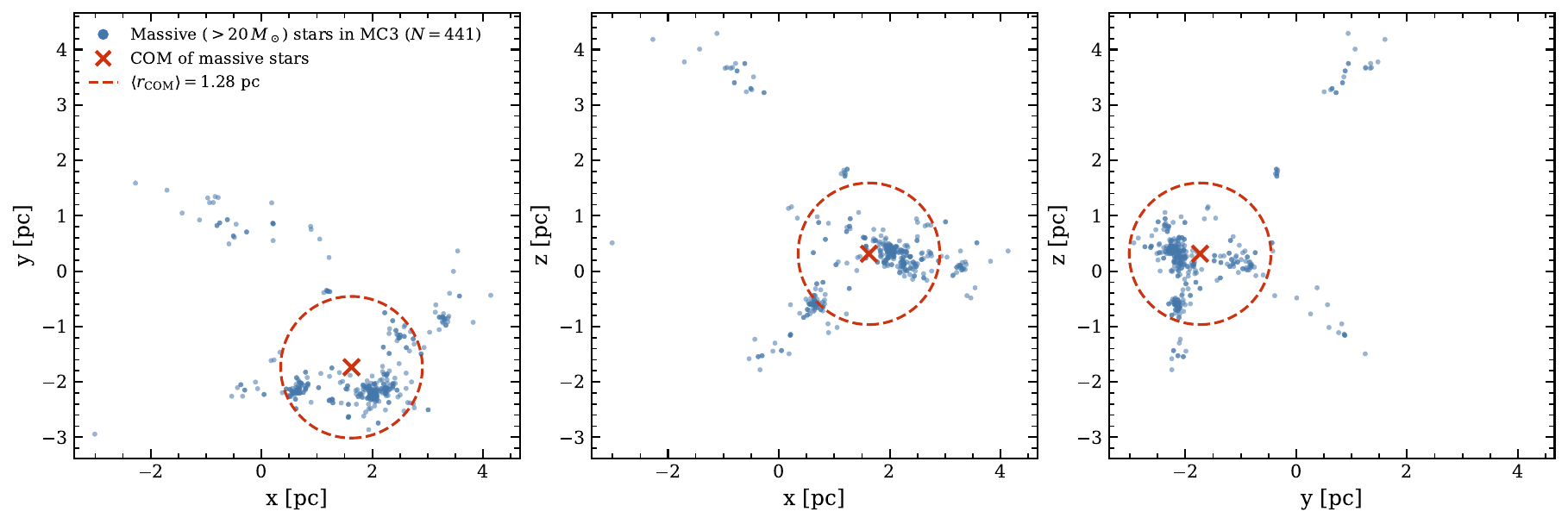}
    \caption{Spatial distribution of massive ($>20\,M_\odot$) stars in M6 (top) and MC3 (bottom) in the $xy$-plane (left), $xz$-plane (middle) and $yz$-plane (right) at first LyC escape. Each blue point shows the location of one massive star. The red cross shows the position of the center of mass of the massive stars. The radius of the dashed circle shows the mean distance from the massive stars to their center of mass $\langle r_{\rm COM} \rangle$. }
    \label{fig:M6_MC3_spatial}
\end{figure}

In Section \ref{sec:f_LyC}, we discussed how the spatial distribution of stars could impact the timescale for LyC escape. Figure \ref{fig:M6_MC3_spatial} shows the spatial distribution of massive ($>20\,M_\odot$) stars at first LyC escape in M6 and MC3, the most massive clusters in Suite 1 and Suite 2, respectively. The figure shows that the stars in M6 are relatively concentrated in one large cluster, while the stars in MC3 are dispersed in scattered subclusters. This suggests that the simulations in Suite 1 are better described by Case B proposed in Section \ref{sec:f_LyC}, while simulations in Suite 2 are better described by Case A.

\section{Mollweide projection of escape fractions}
\label{apx:mollweide}

\begin{figure}[bht]
    \centering
    \includegraphics[width=0.7\linewidth]{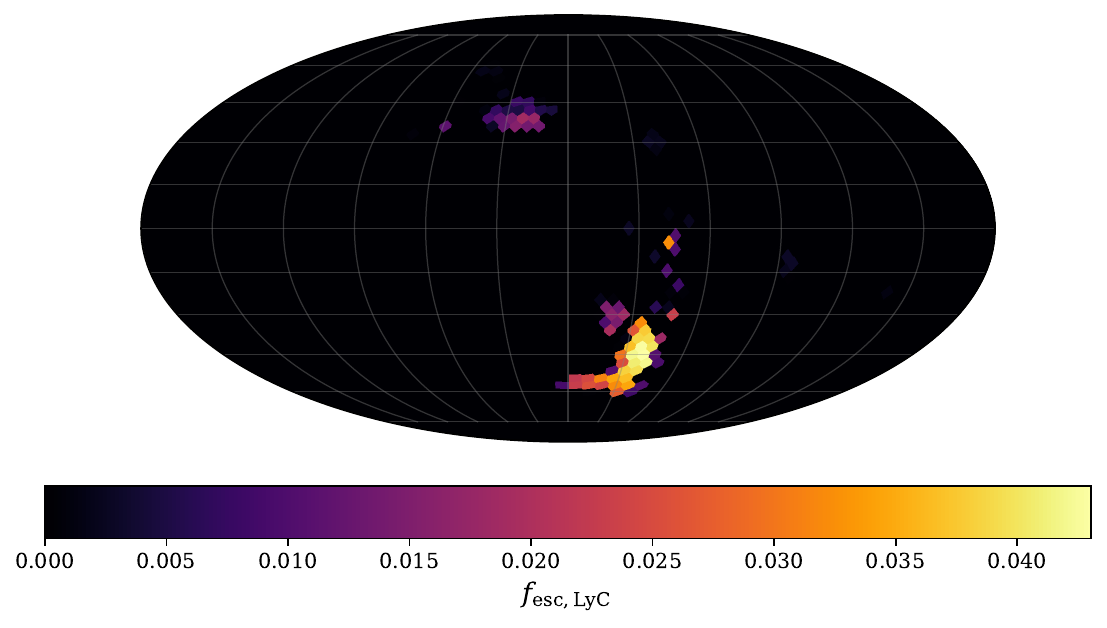}
    \caption{Mollweide projection of $f_{\rm esc,LyC}$ for the last available snapshot of M6 when $\varepsilon=10^{-6}$. A total of 3072 detectors are used.}
    \label{fig:M6_mollweide}
\end{figure}

Figure \ref{fig:M6_mollweide} shows the Mollweide projection of $f_{\rm esc,LyC}$ for the last available snapshot of M6 when $\varepsilon=10^{-6}$. A total of 3072 detectors are used to show the LyC escape at better resolution, although the map has not yet converged with respect to the number of detectors. We see that $f_{\rm esc,LyC}$ is essentially 0 in most directions. In small channels, it is on the order of magnitude of $\sim 0.01$. As a result, the total LyC escape fraction is on the order of magnitude of $\sim 10^{-4}$, as shown in Figure \ref{fig:f_LyC1}. As discussed in Section \ref{sec:reion}, the anisotropy of LyC escape could contribute to the large scatter in $f_{\rm esc,LyC}$ inferred from JWST observations. 

\FloatBarrier
\bibliography{paper}{}
\bibliographystyle{aasjournalv7}



\end{document}